\documentclass[lettersize,journal]{IEEEtran}
\usepackage{amsmath,amsfonts,amssymb}
\usepackage{algorithmic}
\usepackage{algorithm}
\usepackage{array}
\usepackage[caption=false,font=normalsize,labelfont=sf,textfont=sf]{subfig}
\usepackage{textcomp}
\usepackage{stfloats}
\usepackage{url}
\usepackage{verbatim}
\usepackage{graphicx}
\usepackage{makecell}
\usepackage{multirow}
\usepackage{cite}
\usepackage{caption}
\usepackage{subcaption}
\usepackage[export]{adjustbox}
\usepackage{hyperref}
\usepackage{tabularx}
\usepackage{threeparttable}
\usepackage{balance}
\usepackage[table]{xcolor}
\hypersetup{
    colorlinks=true,
    linkcolor=blue,
    citecolor= blue,
    filecolor=magenta,      
    urlcolor=cyan,
    pdftitle={Overleaf Example},
    pdfpagemode=FullScreen,
    }

\usepackage[justification=centering,font=footnotesize]{caption}
\graphicspath{{./figures/}}
\def\BibTeX{{\rm B\kern-.05em{\sc i\kern-.025em b}\kern-.08em
    T\kern-.1667em\lower.7ex\hbox{E}\kern-.125emX}}
\begin{document}
\graphicspath{{./figures/}}
\title{Asymmetric Auxiliary Resonant Commutated Pole Converter with Low Device Stress
\author{Arnab Acharya,~\IEEEmembership{Student Member,~IEEE}, Vivek Thomas Chacko,~\IEEEmembership{Student Member,~IEEE}, \\
and {Raja Ayyanar,~\IEEEmembership{Fellow,~IEEE}}}
}


\maketitle

\begingroup
\renewcommand{\thefootnote}{}
\footnotetext{
\textcopyright~2026 IEEE.
Personal use of this material is permitted.
Permission from IEEE must be obtained for all other uses.
This is the author accepted manuscript of an article
published in IEEE Transactions on Power Electronics.
DOI: \href{https://doi.org/10.1109/TPEL.2026.3720976}
{10.1109/TPEL.2026.3720976}.
}
\endgroup

\begin{abstract}
This article presents a low-voltage-stress asymmetric auxiliary resonant commutated pole (AARCP) topology that achieves zero-voltage switching (ZVS) for all main switches. As inverter penetration in future grids increases, high efficiency becomes critical; however, mitigating hard-switching losses remains challenging, which makes soft-switching techniques increasingly attractive. The proposed AARCP can be applied to a wide range of soft-switched inverter applications and enables ZVS without increasing the voltage stress on the main devices. The auxiliary MOSFET is subjected to only a small voltage stress and is turned off under zero-current switching (ZCS). Because the auxiliary zero-voltage-transition (ZVT) path conducts for only a small fraction of the switching period, its power consumption remains modest. The paper details the design and operation of the ZVT circuit and provides a component-level loss breakdown. A $500~\rm W$, $100~\rm kHz$ AARCP prototype using silicon carbide (SiC) devices is built to validate the analysis. Experimental results confirm full ZVS of the main switches and demonstrate a substantial efficiency gain for the ZVT commutation pole over hard switching, from $95.79\,\%$ to $98.75\,\%$ (\textcolor{black}{for the chosen device with low on-state resistance}), thereby highlighting the effectiveness and scalability of the proposed topology.

\end{abstract}


\section{Introduction}
\IEEEPARstart{W}ITH the accelerating deployment of clean energy technologies, inverter-based resources (IBRs) are becoming ubiquitous, and their anticipated high penetration emphasizes their central role in the future grid \cite{Kabir_kumar_kim}. In a converter-dominated landscape, even small gains in efficiency translate into notable savings in cost and heat, as well as longer component lifetimes. Consequently, architectures that realize soft switching have become pivotal for meeting performance, reliability, and scalability targets, since switching losses often constitute a dominant share of the overall loss mechanism \cite{Xia_Raja}, \cite{Gautam_Musavi_tran}, \cite{Amini_Farzanehfard}. They can not only alleviate switching loss but also attenuate electromagnetic interference (EMI) and switching noise \cite{Divan_Skibinski}, \cite{Seixas_Martins}, \cite{BS_Nathan_V_ramnarayanan}. Soft switching mechanisms are largely categorized into two groups: zero voltage switching (ZVS) and zero current switching (ZCS). ZVS is particularly advantageous when the active devices are majority carrier switches, such as power MOSFETs, because the turn on energy associated with their output capacitance is substantial. By contrast, for insulated gate bipolar transistors (IGBTs), ZCS is generally preferred, since their losses are dominated by turn-off due to the characteristic current tail \cite{jason_Lai_dushan},\cite{tomasin}.Hence, ZVS remains the primary focus of the presented work in this paper due to the use of SiC FETs. 

A conventional route to ZVS is to impose a large switching frequency ripple on the main inductor so that the current reverses each cycle, using this bidirectional current to charge and discharge the device capacitances. Implementations often adopt boundary conduction mode (BCM) with variable frequency control \cite{BCM_2},\cite{bartarseh_BCM} to limit the peak-to-peak swing and the RMS current, achieving soft switching without extra hardware. The prices are substantial: inductor current ripple is nearly twice the fundamental, raising AC copper and core losses; switches incur higher turn-off and conduction losses; ripple is reflected to the input source; and the variable frequency complicates EMI filter design. Moreover, such a large inductor current ripple can render the approach impractical for grid-tied inverter applications, where stringent grid codes impose tight THD limits.

\begin{figure}[t]
	\centering
	\includegraphics[width=\linewidth]{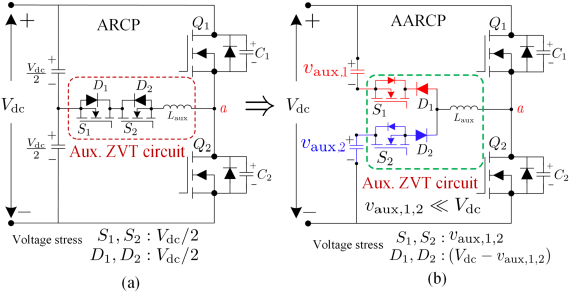}
	\caption{Topology derivation from (a) conventional ARCP to (b) proposed AARCP with reduced voltage stress on auxiliary switches.}
	\label{AARCP}
\end{figure}

Active clamping is also a widely popular technique to enable soft switching with an auxiliary switch \cite{active_clamp_1},\cite{active_clamp_2},\cite{active_clamp_3}, but it introduces extra voltage stress. It preserves conduction losses of the main stage and supports conventional fixed-frequency PWM. However, the scheme in \cite{active_clamp_1} incurs a circulating current because the auxiliary switch conducts in most operating modes. Works in \cite{active_clamp_2},\cite{active_clamp_3} mitigate circulating current by shortening the auxiliary conduction interval, but when the auxiliary switch is off, the resonant inductors remain in series with the snubber capacitors, provoking oscillations that degrade efficiency and elevate device voltage stress.

\begin{figure*}[h]
	\centering
	\includegraphics[width=0.82\textwidth]{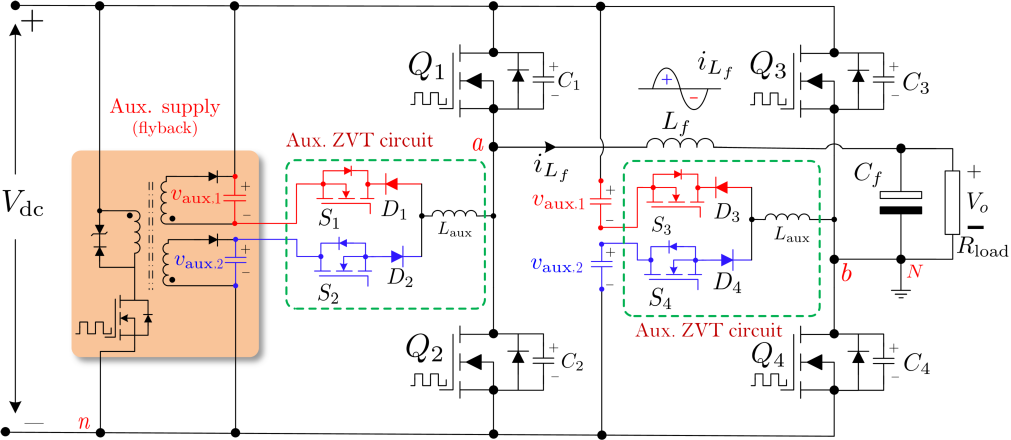}
	\caption{Soft-switched inverter topology with proposed AARCP.}
	\label{ZVT_oprtn}
\end{figure*}

The converters proposed in \cite{Jung_Hwang_Lee_won},\cite{hyun_non_iso_ZVS}, attain ZVS for the main switches using a dedicated auxiliary network composed solely of passive elements. Unlike BCM schemes, this allows small inductor ripple and operation in continuous conduction mode. The principal drawback is the substantial circulating current in the auxiliary path, which harms the efficiency.

A resonant DC-link (RDCL) inverter \cite{RDCL_AKS_Bhatt},\cite{RDCL_divan},\cite{RDCL_dedoncker} uses a resonant network in the DC bus to momentarily swing the link voltage crossing zero only for a brief period around the switching transition, enabling ZVS of the main switches while retaining constant-frequency modulation.
RDCL inverters can exhibit bus-voltage overshoot, which often motivates higher device voltage ratings or supplemental clamps. In addition, the link’s reactive energy is replenished every cycle regardless of load, causing avoidable ESR/auxiliary-path dissipation that is especially punitive at light load and depresses efficiency.

Another widely adopted approach is zero voltage transition (ZVT). Numerous ZVT implementations have been reported \cite{Tao},\cite{macmurray},\cite{Heric},\cite{Lakshmi_zvt},\cite{flyback_ZVT},\cite{HF_inv_ZVT},\cite{Dual-Buck-ZVT}. Simple ZVT cells have enabled soft-switching in high-gain interleaved boost converters \cite{Ankul_Raja} and in power factor correction (PFC) applications as well \cite{Siddharth_Raja},\cite{Zwei_raja}. Unlike fully resonant converters, where resonance is sustained throughout the cycle, ZVT confines the resonance interval only around the switching transitions, thereby preserving the nominal power stage dynamics and control while achieving ZVS turn-on in exchange for a minimal added auxiliary loss.

Auxiliary resonant commutated pole (ARCP) converters \cite{ARCP},\cite{T_Saha_C_Onar} employ an auxiliary ZVT leg, consisting of a resonant inductor and two series-connected switches in a bidirectional configuration, to momentarily steer current and discharge the device output capacitances around the switching transitions, thereby enabling zero-voltage switching (ZVS) of the main switches. However, the auxiliary switches must withstand a high voltage stress of approximately half the dc-bus voltage, and the proportionality of the blocking voltage to the dc-link level significantly limits scalability. In addition, ARCP implementations typically rely on a split dc bus to provide two voltage levels, which introduces capacitor-voltage balancing challenges and additional control complexity.

To overcome these limitations while retaining the benefits of the ZVT approach, an auxiliary ZVT-circuit-based soft-switched commutation pole was introduced in \cite{Arnab_raja}, with initial experimental results provided as a proof of concept. Fig.~\ref{AARCP} shows the evolution of the proposed topology from the conventional ARCP. 
In the conventional ARCP, the voltage stress on the auxiliary devices is symmetrically \(V_{\rm dc}/2\) across the switches and diodes, as shown in Fig.~\ref{AARCP}(a). In the proposed structure, the blocking voltage of the auxiliary switch is instead substantially reduced to a small auxiliary voltage, while the diodes are subjected to the higher blocking voltage, as illustrated in Fig.~\ref{AARCP}(b). From an efficiency standpoint, this asymmetric distribution of voltage stress is advantageous, since diode conduction loss is weakly dependent on voltage rating, whereas switches exhibit strong dependency, roughly scaling on-resistance with the square of the breakdown voltage \cite{Baliga}. The asymmetric behavior in the proposed structure is also reflected in the trajectories of the auxiliary inductor voltage and current during the rising and falling commutation intervals. Owing to this, the topology is henceforth referred to as the \textit{asymmetric auxiliary resonant commutated pole (AARCP)}. This article substantially extends our prior work in \cite{Arnab_raja} by providing a comprehensive exposition of the AARCP soft-switching mechanism and a component-level power-loss breakdown for both the auxiliary and main devices. It further introduces systematic design guidelines and a clear experimental efficiency comparison to quantify the advantage. Finally, the work presents improved hardware results that broaden the experimental scope and rigorously substantiate all claims. 
The major merits of the proposed work are as follows:
\begin{itemize}
    \item The proposed AARCP can be realized with low auxiliary device voltage stress, even for high DC-link voltages, providing better scalability. 
    \item Provides soft-switching for all the main switches of the inverter without increasing their voltage stress. 
    \item Ensures fixed frequency operation and yields minimum additional loss as the ZVT circuit conducts only around switching transitions for $\approx 20\,\%$ of the total period. 
    \item The auxiliary switch itself experiences a ZCS turn-off. 
\end{itemize}
The paper is organized as follows. 
The detailed operation and ZVS mechanism are presented in Section \ref{zvt_method}. Section \ref{loss_design} then addresses the design methodology and power-loss distribution. The theoretical claims are substantiated by experimental results in Section \ref{exp_result}, and the paper is concluded in Section \ref{conc}.

\section{AARCP topology : Operation and Analysis }\label{zvt_method}
\subsection{Topology description}

\begin{figure}[t]
  \centering
  \includegraphics[width=\linewidth]{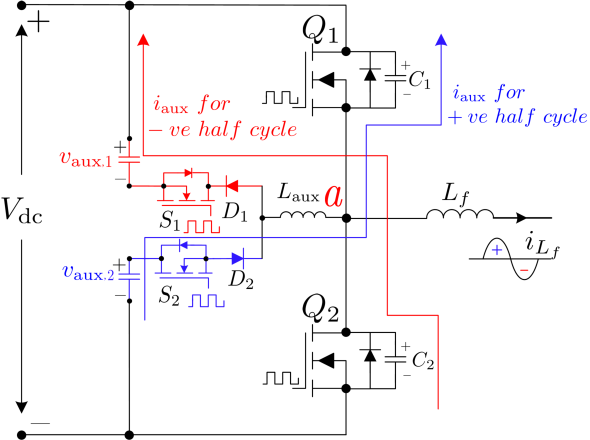}
  \caption{ZVT circuit arrangement for pole-\textit{a}.}
  \label{fig_pole_a}
\end{figure}

Fig.~\ref{ZVT_oprtn} shows the architecture for the proposed AARCP based soft-switched inverter. The ZVT circuit for each pole comprises one small inductor, two switches, and diodes. Any commercial inverter already houses an auxiliary flyback converter to provide power to the sensing and gate drive circuitry. The auxiliary voltage required for the ZVT circuit can be obtained from the same low-power flyback converter with required modifications. The auxiliary voltage is much smaller than the DC link voltage and only around $50~V$. Only two additional windings are needed to support all the poles of the inverter (2 poles for single phase, 3 poles for three-phase). Fig.~\ref{ZVT_oprtn} shows only those flyback secondary windings providing voltages $v_{\rm aux,1}$ and $v_{\rm aux,2}$. For an inverter-based application, the AC currents will have both positive and negative half cycles. Fig.~\ref{fig_pole_a} shows the ZVT circuit arrangement for pole-\textit{a} for both positive (in blue) and negative (in red) half cycles of the current. The auxiliary voltage $v_{\rm aux,1} = v_{\rm aux,2} = v_{\rm aux}$. For ease of understanding, the rest of the discussions and analyses in this paper are focused only on ZVT circuit operation for pole-\textit{a} for the positive half cycle (in blue) of current. The operations for other cases are analogous. However, experimental results for both polarities are shown in Section~\ref{exp_result}. 

Pole‑\textit{a} is the half‑bridge formed by $Q_1$ and $Q_2$. During the positive half‑cycle of $i_{L_f}$, when $Q_1$ is on, current flows from node “$a$” through the filter inductor $L_f$, filter capacitor $C_f$, and through the $R_{\rm load}$ and finally returns through $Q_4$, resembling buck‑converter operation. When $Q_1$ turns off, the positive $i_{L_f}$ is first supported by the output capacitor $C_2$ of the switch $Q_2$. After $C_2$ fully discharges, the current commutates to the body diode of $Q_2$, so $Q_2$ sees $v_{\rm ds,{Q_2}}=0$ and can be turned on with natural ZVS. By contrast, $Q_1$ lacks a favorable turn‑on condition: while off, it blocks the full input voltage by charging $C_1$ to $v_{\rm ds,{Q_1}}=V_{\rm dc}$. During turn‑on, no natural current is available to discharge $C_1$ and forward‑bias the body diode prior to the gate pulse; consequently, the energy stored in $C_1$ is dissipated in $Q_1$, producing hard switching and high losses, which makes it inimical to the interest of high-efficiency operation.
The proposed auxiliary ZVT circuit circumvents this issue by intentionally discharging $C_1$ before $Q_1$ is gated on, forcing body‑diode conduction and enabling ZVS turn‑on. Because the voltage stress on the auxiliary switch $S_2$ is ideally limited to the small auxiliary voltage ($\approx v_{\rm aux}$), a low‑voltage device suffices. This is beneficial, as the MOSFET on‑state resistance generally scales up with roughly the square of the voltage blocking capacity. However, in practice, non-ideal parasitics such as the MOSFET output capacitance and diode junction capacitance in the auxiliary path can introduce a small additional voltage, as discussed in Section~\ref{exp_result} (Fig.\ref{aux_blck_indvdual}). This behavior is not unique to the proposed method and is also observed in ARCP-based implementations \cite{ARCP_overvoltage}.
The auxiliary current $i_{\rm aux}$ is pulsed in nature with a short conduction interval (around $20\%$ of the switching period), which keeps its RMS value and related conduction loss limited. The primary trade‑off is that the diode $D_2$ must withstand a higher blocking voltage of $(V_{\rm dc} - v_{\rm aux})$. In high-efficiency power conversion, it is preferable to assign the higher blocking voltage requirement to a diode rather than a switch, since a diode’s conduction loss is weakly dependent on its voltage rating, whereas a higher-voltage switch typically suffers a substantial increase in on-resistance as $R_{\rm ds, on} \propto v^{2 \sim 2.5}_{\rm ds}$ \cite{Baliga}. Furthermore, using a high-voltage Schottky diode minimizes reverse-recovery losses and switching stress, further improving overall efficiency.

\subsection{ Operating modes and soft-switching mechanism :}

\begin{figure*}[h]
\centering
  \includegraphics[width=\textwidth]{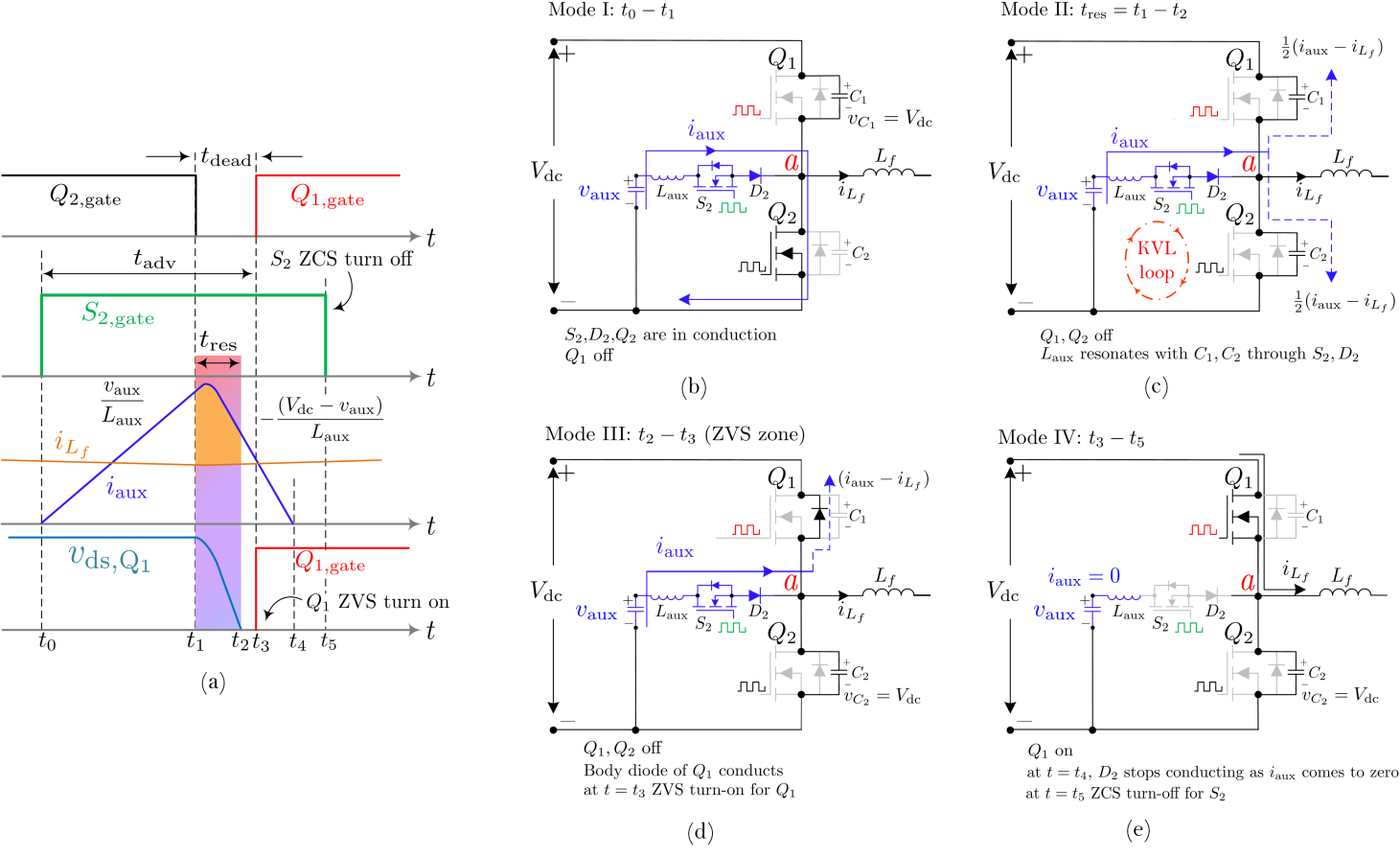}
  \caption{Timing diagram and different modes of operation of the proposed AARCP architecture.}
  \label{fig_timing_modes}
\end{figure*}

The entire operation can be broadly classified into four different modes. Fig.~\ref{fig_timing_modes} shows the timing diagram and the equivalent circuit of the pole-``\textit{a}" for each of the modes. 
 \subsubsection{Mode-I : linear charging of $i_{\rm aux}$ ($t_0 \sim t_1$)}
 
\begin{figure}[t]
\centering
  \includegraphics[width=\linewidth]{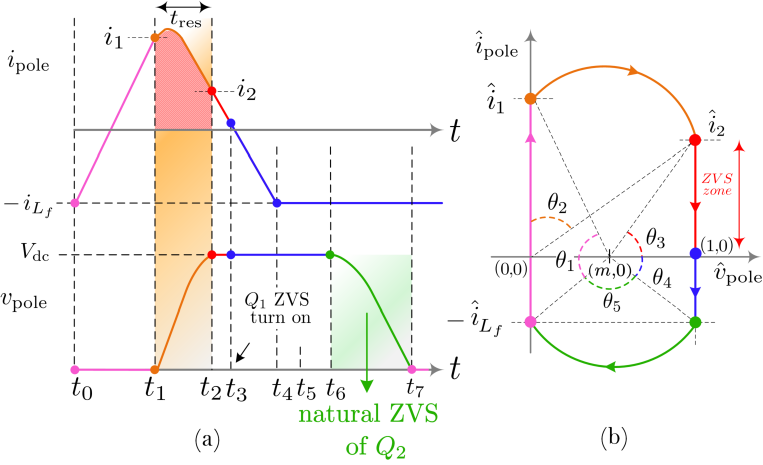}
  \caption{ (a) Time domain waveform for the net pole current and pole voltage; (b) State-plane trajectory of the pole current and pole voltage}
  \label{fig_state_plane}
\end{figure}

Prior to Mode-I, i.e., before $t = t_0$, switch $Q_2$ is conducting while $Q_1$ and $S_2$ remain off. In this state, $Q_1$ blocks the full DC-link voltage $V_{\rm dc}$, whereas ideally $S_2$ blocks only the auxiliary voltage $v_{\rm aux}$.
When the ZVT circuit is enabled by turning on $S_2$ at $t_0$, the auxiliary current $i_{\rm aux}$ begins to rise linearly through $L_{\rm aux}$, $S_2$, $D_2$, and $Q_2$ (Fig.~\ref{fig_timing_modes}(a), (b)) with a slope of ${v_{\rm aux}}/{L_{\rm aux}}$. An appropriate choice of advance time $t_{\rm adv}$ ensures that the ZVT circuit is activated such that $i_{\rm aux}$ reaches the desired peak value (Fig.~\ref{fig_timing_modes}(a)).  
The auxiliary current is allowed to exceed the filter current, and once $i_{\rm aux}$ surpasses $i_{L_f}$, the net pole current at node ``$a$'' becomes $i_{\rm pole} = (i_{\rm aux} - i_{L_f})$. This current is essential for enabling ZVS. During this interval, $i_{\rm pole}$ increases from $-i_{L_f}$ to $i_1$, while the pole voltage remains clamped at $v_{\rm pole} = v_{\rm ds,Q_2} = 0$ (Fig.~\ref{fig_state_plane}(a)). Consequently, in the normalized state-plane, the trajectory moves vertically along the current axis, covering an angular distance of $\theta_1 = \omega_{sw}(t_1 - t_0)$ with respect to the point $(m,0)$, as shown in Fig.~\ref{fig_state_plane}(b) (pink segment). Here, $\omega_{sw}$ corresponds to the inverter switching frequency and $m$ is the duty ratio of $Q_2$. The state-plane trajectory is normalized using $V_{\rm dc}$ as the base voltage and $V_{\rm dc}/Z_c$ as the base current, where $\displaystyle Z_c = \sqrt{\frac{L_{\rm aux}}{2C_{\rm oss}}}$ is the characteristic impedance. The normalized pole voltage and current are denoted by $\hat{v}_{\rm pole}$ and $\hat{i}_{\rm pole}$, respectively.  

At $t_1$, $Q_2$ is turned off, marking the end of Mode-I. The auxiliary and pole currents at this instant are given by  
\begin{align}
    {i_{\rm aux}(t)}\bigg\rvert_{t = t_1} &= \frac{v_{\rm aux}}{L_{\rm aux}}~(t_1 - t_0), \\
    {i_{\rm pole}(t)}\bigg\rvert_{t = t_1} &= i_1 = -i_{L_f} + \frac{v_{\rm aux}}{L_{\rm aux}}~(t_1 - t_0). \label{i_1}
\end{align}

\subsubsection{Mode-II : resonating interval ($t_1 \sim t_2$)}

After the turn-off of switch $Q_2$, the operation enters Mode-II, corresponding to the resonant interval $t_{\rm res}$, where the auxiliary inductor $L_{\rm aux}$ resonates with the MOSFET output capacitances $C_1$ and $C_2$. During this mode, half of the pole current discharges $C_1$, while the other half charges $C_2$ (Fig.~\ref{fig_timing_modes}(c)). Since a practical design typically employs identical devices for $Q_1$ and $Q_2$, their output capacitances can be considered equal, i.e., $C_1 = C_2 = C_{\rm oss}$. Applying KVL along the auxiliary loop in Fig.~\ref{fig_timing_modes}(c) gives
\begin{equation}{\label{kvl_res}}
v_{\rm aux} - L_{\rm aux}\frac{{\rm d}i_{\rm aux}(t)}{{\rm d}t} - \frac{1}{2C_{\rm oss}}\int {[i_{\rm aux}(t) - I_{L_f}]~{\rm d}t} = 0
\end{equation}
As $t_{\rm res} \ll T_{sw}$, the filter inductor current can be assumed constant throughout this interval, i.e., $i_{L_f} \approx I_{L_f}$.  

\textit{Solution for the auxiliary current:}  
Taking the time derivative of (\ref{kvl_res}) yields
\begin{equation}{\label{derivative_kvl}}
L_{\rm aux}\frac{{\rm d^2}i_{\rm aux}(t)}{{\rm d}t^2} - \frac{1}{2C_{\rm oss}} [i_{\rm aux}(t) - I_{L_f}] = 0.
\end{equation}
Applying the Laplace transform to (\ref{derivative_kvl}) and solving for $i_{\rm aux}(s)$ gives
\begin{equation}{\label{laplace_iaux}}
i_{\rm aux}(s)  = \frac{I_{L_f} {\omega_0}^2}{(s^2 + {\omega_0}^2)~s} + \frac{s}{(s^2 + {\omega_0}^2)}~i_{\rm aux}(t_1),
\end{equation}
where $i_{\rm aux}(t_1)$ is the initial current at the start of Mode-II, and $\omega_0$ is the resonant frequency,
\begin{equation*}
\omega_0 = \left(\frac{1}{2L_{\rm aux}C_{\rm oss}}\right)^{1/2}
\end{equation*}
Taking the inverse Laplace transform, the time-domain expression of the auxiliary current becomes
\begin{align}\label{ia_t}
i_{\rm aux}(t) &= \mathcal{L}^{-1} \{i_{\rm aux}(s)\} \nonumber\\
               &= I_{L_f}[1- \cos(\omega_0 t)] + i_{\rm aux}(t_1)\cos(\omega_0 t).
\end{align}

\textit{Solution for the capacitor voltage:}  
As shown in Fig.~\ref{fig_timing_modes}(c), the output capacitor of $Q_1$ is discharged from $V_{\rm dc}$ by $\tfrac{1}{2}i_{\rm pole}$. Its voltage can be expressed as
\begin{align}{\label{derivative_vc1}}
v_{C_1}(t) &= -\frac{1}{C_{\rm oss}}\int \tfrac{1}{2}i_{\rm pole}(t)~{\rm d}t \nonumber\\
           &= -\frac{1}{2C_{\rm oss}}\int[i_{\rm aux}(t) - I_{L_f}]~{\rm d}t  \nonumber\\
\frac{{\rm d}v_{C_1}}{{\rm d}t} &= -\frac{1}{2C_{\rm oss}}[i_{\rm aux}(t) - I_{L_f}]
\end{align}
Taking the Laplace transform of (\ref{derivative_vc1}) and solving for $v_{C_1}(s)$ gives
\begin{equation}{\label{laplace_vc1}}
v_{C_1}(s)  = \frac{V_{\rm dc}}{s} - \frac{[i_{\rm aux}(t_1) - I_{L_f}]}{2C_{\rm oss}(s^2 + {\omega_0}^2)}
\end{equation}
Finally, the time-domain capacitor voltage is obtained as
\begin{align}{\label{vc_t}}
v_{C_1}(t) &= \mathcal{L}^{-1}\{v_{C_1}(s)\} \nonumber\\
           &= V_{\rm dc} - \frac{[i_{\rm aux}(t_1) - I_{L_f}]}{2C_{\rm oss}\omega_0}\sin(\omega_0 t)
\end{align}

By the end of $t_{\rm res}$, $C_1$ is completely discharged to zero by half the pole current. This defines the minimum dead time $t_{\rm dead,min}$ required to achieve ZVS for $Q_1$, which can be obtained by setting $v_{C_1}=0$ in (\ref{vc_t}):
\begin{align}
t_{\rm dead,min} = t_{\rm res} &= \frac{1}{\omega_0}\sin^{-1}\!\left(\frac{2C_{\rm oss}\omega_0 V_{\rm dc}}{[i_{\rm aux}(t_1) - I_{L_f}]}\right) \nonumber\\
&= \frac{1}{\omega_0}\sin^{-1}\!\left(\frac{V_{\rm dc}}{i_1 Z_c}\right) \label{td_min}
\end{align}
where $i_1 = [i_{\rm aux}(t_1) - I_{L_f}]$ (from (\ref{i_1})) and $Z_c$ is the characteristic impedance of the resonant circuit. During Mode-II, the pole voltage rises to $V_{\rm dc}$ and the pole current transitions from $i_1$ to $i_2$, as illustrated in Fig.~\ref{fig_state_plane}(a). From (\ref{vc_t}), it follows that
\begin{align}
v_{C_1} + v_{\rm pole} &= V_{\rm dc} \nonumber\\
v^2_{\rm pole} &= (v_{C_1} - V_{\rm dc})^2 \nonumber \\
               &= [i_{\rm aux}(t_1) - I_{L_f}]^2 Z_c^2 \sin^2(\omega_0 t) \nonumber\\
               &= i_1^2 Z_c^2 \sin^2(\omega_0 t)
\end{align}
Similarly, from (\ref{ia_t}):
\begin{align}\label{state_abs}
i^2_{\rm pole} &= i_1^2 \cos^2(\omega_0 t) \nonumber\\
v^2_{\rm pole} + i^2_{\rm pole}Z_c^2 &= i_1^2 Z_c^2
\end{align}

Normalizing with respect to the base voltage $V_{\rm dc}$ and base current $V_{\rm dc}/Z_c$, (\ref{state_abs}) becomes
\begin{equation} \label{state_norm}
\hat{v}^2_{\rm pole} + \hat{i}^2_{\rm pole} = \frac{i_1^2 Z_c^2}{V_{\rm dc}^2} = \hat{i}_1^2
\end{equation}
Equation (\ref{state_norm}) represents the normalized state-plane trajectory for the resonant interval, which forms a circular arc centered at $(0,0)$ with radius $\hat{i}_1$, as shown in Fig.~\ref{fig_state_plane}(b) (orange segment). The trajectory begins at $\hat{i}_1 = i_1 Z_c/V_{\rm dc}$ and terminates at $\hat{i}_2 = i_2 Z_c/V_{\rm dc}$. The angular distance covered by the trajectory with respect to its center is $\theta_2 = \omega_0(t_2-t_1) = \omega_0t_{\rm res}$. At the end of Mode-II, the pole current $i_2$ can be obtained from (\ref{i_1}) and (\ref{ia_t}) as
\begin{equation}
i_{\rm pole}(t)\big|_{t = t_2} = i_2 = i_1 \cos(\omega_0 t_{\rm res})
\end{equation}

\subsubsection{Mode III: ZVS zone ($t_2 \sim t_3$)}

At the end of the resonant interval, $C_1$ is fully discharged, $C_2$ is charged to $V_{\rm dc}$, and the current through $C_2$ ceases. At $t_2$, the entire pole current $i_{\rm pole}$ commutates to the body diode of $Q_1$, clamping $v_{\rm ds,{Q_1}}$ to zero (Fig.~\ref{fig_timing_modes}(d)). As long as $i_{\rm aux}$ remains greater than $i_{L_f}$, the body diode of $Q_1$ stays forward-biased, maintaining $v_{\rm ds,{Q_1}} = 0$ until $t_3$. The interval $(t_2 - t_3)$ therefore defines the \textit{ZVS zone}, within which $Q_1$ must be gated on to achieve ZVS. This condition imposes an upper bound on the permissible dead time, denoted as $t_{\rm dead,max}$. During this interval, $i_{\rm aux}$ decreases linearly with a slope of $\displaystyle \frac{(V_{\rm dc}-v_{\rm aux})}{L_{\rm aux}}$. At $t_3$, $i_{\rm aux} \approx i_{L_f}$ and $i_{\rm pole} \approx 0$. The time required for the auxiliary current to discharge to $I_{L_f}$, i.e., until the pole current reaches zero, can be expressed as (Fig.~\ref{fig_state_plane}(a)):
\begin{align}
    (t_3 - t_2) &=  \frac{L_{\rm aux} i_2}{(V_{\rm dc}-v_{\rm aux})} \nonumber \\
    &= \frac{L_{\rm aux} i_1}{(V_{\rm dc}-v_{\rm aux})}\cos(\omega_0 t_{\rm res})
\end{align}

Accordingly, the maximum allowable dead time can be calculated as
\begin{align}
     t_{\rm dead,max} &=  t_{\rm dead,min} + (t_3 - t_2) \nonumber \\    
    &= \frac{1}{\omega_0}\sin^{-1}\!\left(\frac{V_{\rm dc}}{i_1 Z_c}\right) 
    + \frac{L_{\rm aux} i_1}{(V_{\rm dc}-v_{\rm aux})}\cos(\omega_0 t_{\rm res})
\end{align}

In practice, the dead time $t_{\rm dead}$ is selected such that  
\[
t_{\rm dead,min} \leq t_{\rm dead} \leq t_{\rm dead,max}
\]  
At $t=t_3$, the main switch $Q_1$ is thus turned on under ZVS.  

During this mode, the pole voltage remains clamped at $V_{\rm dc}$, while the pole current decreases from $i_2$ to zero. Consequently, in the normalized state plane, the trajectory descends vertically to the $(1,0)$ point, as illustrated by the red segment in Fig.~\ref{fig_state_plane}(b). The corresponding angular displacement is given by $\theta_3 = \omega_{sw}(t_3 - t_2)$. \\

\subsubsection{Mode IV: ZCS turn-Off of $S_2$ ($t_3 \sim t_5$)}  
Following the ZVS turn-on of $Q_1$, the auxiliary current decays to zero at $t = t_4$, causing the diode $D_2$ to cease conduction. Under reverse-bias, $D_2$ sustains a blocking voltage of $(V_{\rm dc} - v_{\rm aux})$ and no current flows through the ZVT circuit. Throughout this interval, the pole voltage remains clamped at $V_{\rm dc}$, identical to the preceding mode, while the pole current returns to $-I_{L_f}$. The corresponding state-plane trajectory is depicted by the blue segment in Fig.~\ref{fig_state_plane}(b), spanning an angular distance of $\theta_4 = \omega_{sw}(t_4-t_3)$. Finally, at $t = t_5$, the auxiliary switch $S_2$ can be turned off under zero-current switching (ZCS), as illustrated in Fig.~\ref{fig_timing_modes}(a) and (e), which completes the ZVT operation.
In order to ensure ZCS, the following timing constraint must be satisfied to avoid abrupt interruption of auxiliary inductor current, 
\begin{equation}
    i_{\rm aux}(t_2) - \frac{V_{\rm dc} - v_{\rm aux}}{L_{\rm aux}}(t_5 - t_2)\leq0
\end{equation}

Similarly, when the bottom switch $Q_2$ turns on with natural ZVS during the interval $(t_6 \sim t_7)$, the pole voltage is discharged to zero, while the pole current value is $-I_{L_f}$ before and after the resonance. The corresponding state plane follows a circular arc with the center at $(m,0)$ with an angular sweep of $\theta_5 = {\omega}^\prime_0(t_7 - t_6)$ where $ {\omega}^\prime_0 = \sqrt{1/{2L_fC_{\rm oss}}}$ as shown in the green segment of Fig.~\ref{fig_state_plane}(a) and (b). 
It is noteworthy that among all the segments of the normalized state plane trajectory of the entire operation discussed above, only the two resonating segments have angular frequencies corresponding to their resonating frequencies $\omega_0$ and ${\omega}^\prime_0$. All other segments have an angular displacement corresponding to the switching frequency. \\

\section{Design Aspects and Power Loss Distribution of the ZVT Circuit}\label{loss_design}
\subsection{Choice of $L_{\rm aux}$ :}
The equation (\ref{ia_t}) dictates the auxiliary current behavior during the $t_{\rm res}$ interval. It is an obvious designer's choice to keep the resonant frequency of the ZVT auxiliary network much higher than the inverter switching frequency to ensure that the resonant transition completes well within the dead time requirement ($\omega_0 \gg \omega_{sw}$). 
If the resonant frequency is low, the auxiliary commutation interval would occupy a significant portion of the switching period. A short resonant interval not only secures reliable ZVS but also limits the conduction duration of the auxiliary branch, thereby reducing RMS current stress and conduction losses. To guarantee optimal commutation of the auxiliary ZVT circuit, the total resonant period  $T_0 = 2\pi/\omega_0$ is chosen to be only about $5\%$ of the switching period $T_{sw} = 10~\mu s$.
\[
{T_0}/{T_{sw}} = 0.05  
\] 
The Wolfspeed SiC discrete device ${\rm C3M0016120K}$ is employed for both $Q_1$ and $Q_2$. The datasheet specifies the turn-on delay time and rise time of this device as $34~\rm ns$ and $33~\rm ns$, respectively, making a total turn-on time of $67~\rm ns$. To provide a slightly additional design margin, the minimum dead time is selected as $t_{\rm dead, min} = 80~\rm ns$, corresponding to only $\sim 15\%$ of the total resonant period $T_0$.
In ZVS analysis, using the time-related $C_{\rm oss}$ is more accurate than the energy-related $C_{\rm oss}$ specified in datasheets, since it directly reflects the effective capacitance seen during the dynamic voltage transition, which governs the charging and discharging behavior critical to achieving soft switching.
This value is typically $\sim1.5$ times larger than the energy-related value \cite{kolar_coss_er_tr}. Hence, the effective time-related capacitance for each switch would be $345~ pF$.
The auxiliary inductance for the ZVT circuit can be obtained as $L_{\rm aux} \approx 10~\mu H$ using,

\begin{align}
    L_{\rm aux} &= {1}/{(2C_{oss}{\omega_0}^2}) \label{Laux}
\end{align}
$\rm WE7443641000$ from $\rm W\ddot{u}rth~electronics$ is used as $L_{\rm aux}$ for prototyping. It can be observed that an excessively small $L_{\rm aux}$ results in a very high $\displaystyle {\rm d}{i_{\rm aux}}/{{\rm d}t}$ during the $i_{\rm aux}$ falling interval, as the inductor sees a large voltage of $(V_{\rm dc}-v_{\rm aux})$, thereby enforcing an impractical dead-time requirement. 

\subsection{Minimum peak auxiliary current requirement :}
During the turning-on instance of $Q_1$, the ZVT circuit artificially creates a current to discharge the output MOSFET capacitor and force the body diode of the same to conduct just before applying the gate pulse. In the interval $t_{\rm res}$, it uses the energy stored in the auxiliary inductor to displace the charge stored in $C_1$ and charge $C_2$. Hence, the charge enclosed by $i_{\rm pole}$ during this period, as shown in the red shaded area in Fig.~\ref{fig_state_plane}(a), is equal to the total charge stored in the capacitors $C_1$ and $C_2$. 

\begin{align}\label{iaux_pk}
    2C_{\rm oss}V_{\rm dc} &= \int_{t_1}^{t_2}{i_{\rm pole}(t)}~{\rm d}t \nonumber\\
    &= \int_{t_1}^{t_2}[i_{\rm aux,pk} - I_{L_f}]~{\rm cos(\omega_0t)}~{\rm d}t ~~[\rm {using~(\ref{ia_t})}] \nonumber \\
    &= \frac{[i_{\rm aux,pk} - I_{L_f}]}{\omega_0}~{\rm sin}(\omega_0\underbrace{[t_2-t_1]}_{(t_{\rm dead,min})}) \nonumber \\
    i_{\rm aux,pk} &= \frac{2C_{\rm oss}V_{\rm dc}\omega_0}{{\rm sin}~(\omega_0t_{\rm dead,min})} + I_{L_f}   
\end{align} 
where $i_{\rm aux,pk}$ is the minimum peak current in the auxiliary circuit required to displace the total charge of the MOSFET capacitor and achieve ZVS. 
For converter specification in buck-mode given in Section.\ref{exp_result}, Table-\ref{tab:test_spec}, using (\ref{iaux_pk}), the required $i_{\rm aux,pk}$ can be found to be $\approx 7.7~A$. 

\subsection{Choice of $S_{2}$ and $D_2$ and corresponding voltage stress:} 

Before $t = t_0$, when switch $Q_2$ is conducting and the auxiliary ZVT circuit is inactive, device $S_2$ blocks only the auxiliary supply voltage $v_{\rm aux}$ (Fig.~\ref{fig_timing_modes}(a)). $\rm SQJA20EP$, an N-channel MOSFET from Vishay is used. The selection of $v_{\rm aux}$, discussed later, is primarily dictated by the loss profile of the auxiliary circuit. In contrast, the auxiliary diode $D_2$ must block a voltage of $(V_{\rm dc} - v_{\rm aux})$, which can be substantial and represents the key design trade-off. In high-efficiency power conversion, assigning the higher blocking voltage requirement to a diode rather than to a switch is preferable, as diode conduction losses are relatively insensitive to voltage rating, whereas the on-resistance of high-voltage switches increases considerably. Furthermore, adopting a high-voltage Schottky diode mitigates reverse-recovery losses and switching stress, thereby improving overall efficiency. In the experiment, $\rm STPSC10065DLF$ by ST microelectronics, a $650~V, 10~A$ Schottky silicon carbide diode is used. 

\subsection{Power loss distribution of the ZVT circuit :}
Different types of losses associated with the ZVT circuit determine the impact of the auxiliary branch on the overall efficiency of the converter and, therefore, must be carefully quantified during the design process.  
 
\subsubsection{Conduction loss}
The conduction loss is constituted by the resistance offered by the MOSFET in its on-state ($R_{\rm ds,on}$) and the DC resistance ($R_{{\rm dc}, L_{\rm aux}}$) of the inductor $L_{\rm aux}$, the datasheet values of which are $0.05~\Omega$ and $2.64~m\Omega$ respectively. 
The conduction loss can be calculated assuming $i_{\rm aux}$ is triangular, using 
\begin{align}  
    I_{\rm aux,RMS}^2 &= \frac{1}{T_{sw}} \int_0^{T_{sw}} i_{\rm aux}^2(t)~{\rm d}t \nonumber\\
                      &= \frac{1}{T_{sw}} \bigg[\int_0^{t_{\rm adv} + (t_4 - t_3)} i_{\rm aux}^2(t)~{\rm d}t ~ + ~\int_{t_4}^{T_{sw}}0~{\rm d}t \bigg] \nonumber\\
                      &= \frac{i_{\rm aux,pk}^2}{3T_{sw}}\bigg[t_{\rm adv} + \frac{L_{\rm aux} I_{L_f}}{(V_{\rm dc} - v_{\rm aux})}\bigg] \\
    P_{\rm cond, \rm aux} &= I_{\rm aux,RMS}^2~(R_{\rm ds,on} + R_{{\rm dc}, L_{\rm aux}}) = 0.209~W\label{p_cond}
\end{align}

\subsubsection{MOSFET output capacitance loss}
The auxiliary switch $S_2$ turns on with zero current, avoiding any voltage and current overlap loss. However, the MOSFET output capacitor ($C_{\rm oss, S_2}$) dissipates its stored energy into the channel, which is lost during the turn-on process. This can be quantified as, 
\begin{equation}\label{MOSFET_Coss_loss}
    P_{\rm cap, \rm aux} = \frac{1}{2}~C_{\rm oss,S_2}~{v^2_{\rm aux}}~f_{sw} = 0.094~W
\end{equation}
The output capacitor of the selected MOSFET is $770~pF$, and the corresponding loss incurred is $0.094~W$.

\subsubsection{Diode forward conduction loss}
The forward voltage drop for the selected diode is $v_f = 1.3~V$, and the forward conduction loss can be quantified as, 
\begin{align}
     I_{\rm aux, avg} &= \frac{1}{T_{sw}}~\int_0^{T_{sw}} i_{\rm aux}(t)~{\rm d}t \nonumber \\ 
     &= \frac{i_{\rm aux,pk}}{2T_{sw}}\bigg[t_{\rm adv} + \frac{L_{\rm aux} I_{L_f}}{(V_{\rm dc} - v_{\rm aux})}\bigg]\\
     P_{fwd, \rm aux} &= v_f~I_{\rm aux, avg} = 1.02~W
\end{align}

\subsubsection{Core loss in auxiliary inductor}
From Fig.~\ref{fig_timing_modes}(a), the effective voltage difference ($V_{L_{\rm aux}} (t)$) experienced by the inductor $L_{\rm aux}$ during the auxiliary commutation interval is given by (assuming the resonating interval to be very small for the core loss calculation purpose),
\[
V_{L_{\rm aux}} (t) = 
\begin{cases}
  v_{\rm aux} & \text{for $t_0 \leq t \leq t_1$} \\
 (V_{\rm dc} - v_{\rm aux})  &\text{for $t_1 \leq t \leq t_4$} 
\end{cases}
\]
This voltage difference drives the flux excursion within the core. The incremental flux density change $\Delta B_{\rm aux}$ associated with this interval is expressed in terms of the applied volt-second using, 
\begin{equation}
    \Delta B_{\rm aux}
    \;=\;
    \frac{1}{N_{a} A_{e}}
    \!\int_{0}^{t} \! V_{L_{\rm aux}}(t)\, {\rm d}t
    \label{eq:deltaB_adv}
\end{equation}
where $N_{a}$ is the number of turns and $A_{e}$ is the effective core cross-sectional area.
The total core loss over the effective core volume ($V_e$) for ferrite materials can be described by the generalized Steinmetz equation:
\begin{equation}
    P_{\rm core,aux} = k_{c}\, V_e \,f_{sw}^{\alpha}\, (\Delta B_{\rm aux})^{\beta} = 0.052~W
    \label{eq:steinmetz}
\end{equation}
where $k_{\text{c}}$ is the Steinmetz coefficient, $f_{sw}$ is the switching frequency, and $\alpha$ and $\beta$ are empirically determined exponents that depend on the magnetic material.  
\textcolor{black}{The auxiliary inductor $L_{\text{aux}}$ utilizes a $\mathrm{WE7443641000}$ ($10~\mu\mathrm{H}$) component from $\mathrm{W\ddot{u}rth~Elektronik}$, constructed with a MnZn ferrite core characterized in the datasheet \cite{MnZn_ferrite} by typical values of Steinmetz exponents as $\alpha \approx 1.6$ and $\beta \approx 2.3$. The core structure is $\rm PQ2620$, which has an effective cross-sectional area $A_e = 119\,{\rm mm^2}$ and effective core volume $V_e = 5490\,{\rm mm^3}$ \cite{PQ2620}. The inductance factor $A_L = 4800 \pm 25\,\%~{\rm nH/N^2}$.} The Steinmetz constant can be calculated to be $k_c \approx 8 \times 10^{-7}$. This formulation explicitly captures the dependence of the auxiliary inductor’s core loss on both the voltage stress ($V_{L_{\rm aux}}$) and the advance duration ($t_{\rm adv}$), and is employed to quantify the incremental core-loss contribution of $L_{\rm aux}$ within the composite power-loss surface illustrated in Fig.~\ref{ZVT_loss}(a).

\subsection{Choice of auxiliary voltage $v_{\rm aux}$ and advance time $t_{\rm adv}$ :}

\begin{figure*}[h]
	\centering
	\includegraphics[width=\textwidth]{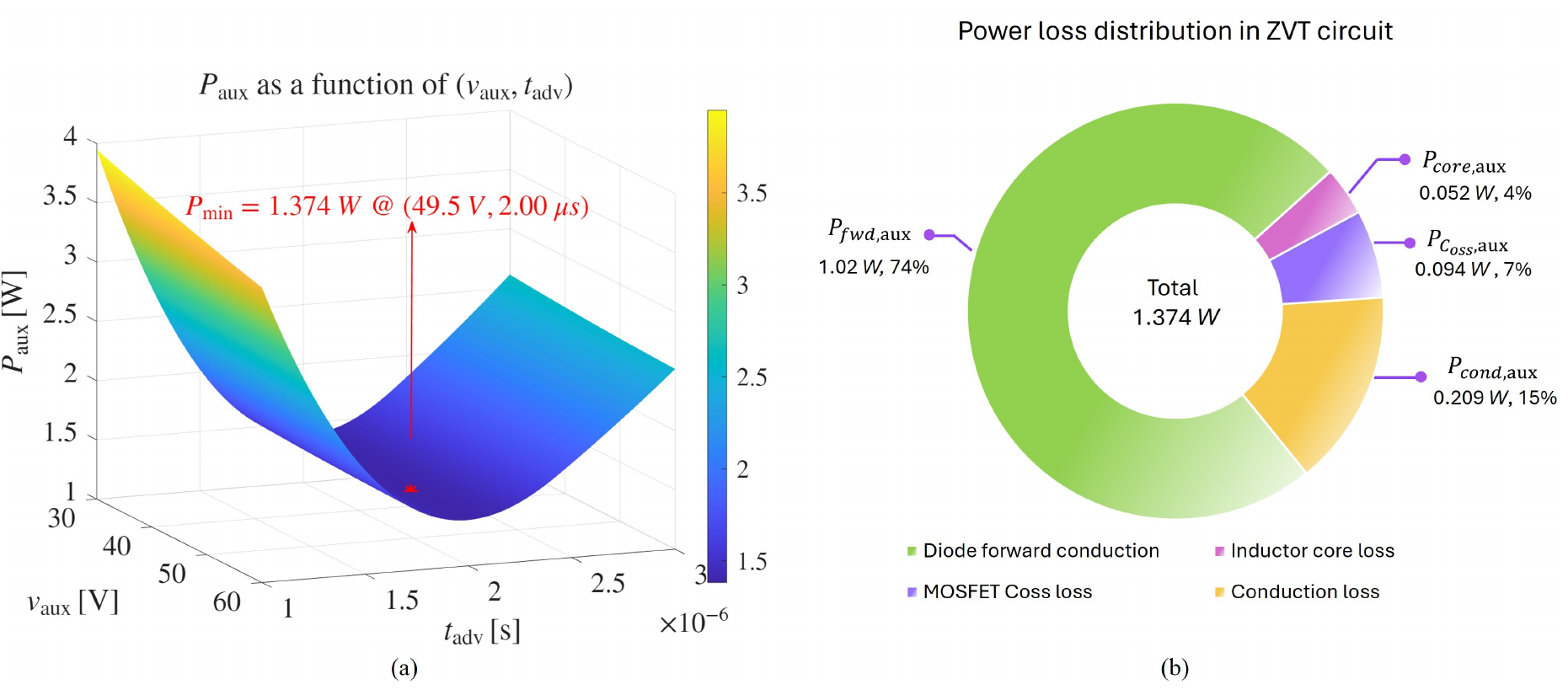}
	\caption{(a) $P_{\rm aux}$ surface plot with varying $v_{\rm aux}$ and $t_{\rm adv}$ where the $P_{\rm min} =1.374~W$ occurs at $(49.5~V,2~\mu s)$ ; (b) The loss distribution in the ZVT circuit highlights that the diode $D_2$ alone comprises almost $74\,\%$ of the total loss in terms of $P_{fwd,\rm aux}= 1.02~W$.}
	\label{ZVT_loss}
\end{figure*}

The selection of the auxiliary voltage and the advance time is critically governed by the total power dissipated within the auxiliary branch. The objective is to identify the operating pair $(v_{\rm {aux}},\,t_{\rm {adv}})$ that minimizes the overall loss $P_{\rm {aux}}$, thereby ensuring high efficiency and effective soft-switching operation. The total auxiliary loss ($P_{\rm aux}$) is the sum of all losses expended in each of the components of the ZVT circuit that participate in the commutation process. When $P_{\rm {aux}}$ is evaluated across a range of auxiliary voltages and advance times, it forms a continuous two-dimensional loss surface. The optimal operating point corresponds to the minimum of this surface, physically signifying the equilibrium between the competing losses, where the loss gradients with respect to both parameters vanish, i.e.,
\begin{align*}
    P_{\rm aux}(v_{\rm aux},t_{\rm adv}) \, = \, &P_{\rm cond,{\rm aux}}\,+\,P_{\rm cap,{\rm aux}} \\
    &+ \, P_{fwd,{\rm aux}}\,+\,P_{\rm core,aux}
\end{align*}
\begin{equation}
\frac{\partial P_{\rm {aux}}}{\partial v_{\rm {aux}}} = 0,
\qquad
\frac{\partial P_{\rm {aux}}}{\partial t_{\rm {adv}}} = 0.
\end{equation}
Fig.~\ref{ZVT_loss}(a) shows the surface plot using MATLAB with the minima at $v_{\rm aux} = 49.5~V\,,\,t_{\rm adv}=2~\mu s$ and the total loss incurred at that point is $1.374~W$. For the practical test setup, an auxiliary voltage of $50~V$ and an advance time of $2.1~\mu s$ is used, which provides the desired trade-off between reliable ZVS operation and minimal auxiliary power dissipation. Fig.~\ref{ZVT_loss}(b) shows the breakdown of each loss. It can be seen that the diode $D_2$ constitutes the highest share of all losses incurred into the ZVT circuit.  The forward conduction loss of $1.02~W$ constitutes $74\,\%$ of all the combined losses in the auxiliary branch. The remaining losses are dominated by conduction ($0.209~\rm W$), followed by MOSFET output capacitance loss ($0.094~\rm W$) and inductor core loss ($0.052~\rm W$).

\subsection{Adaptive scheduling of $t_{\rm adv}$ for inverter operation:}
\begin{figure}[t]
	\centering
	\includegraphics[width=\linewidth]{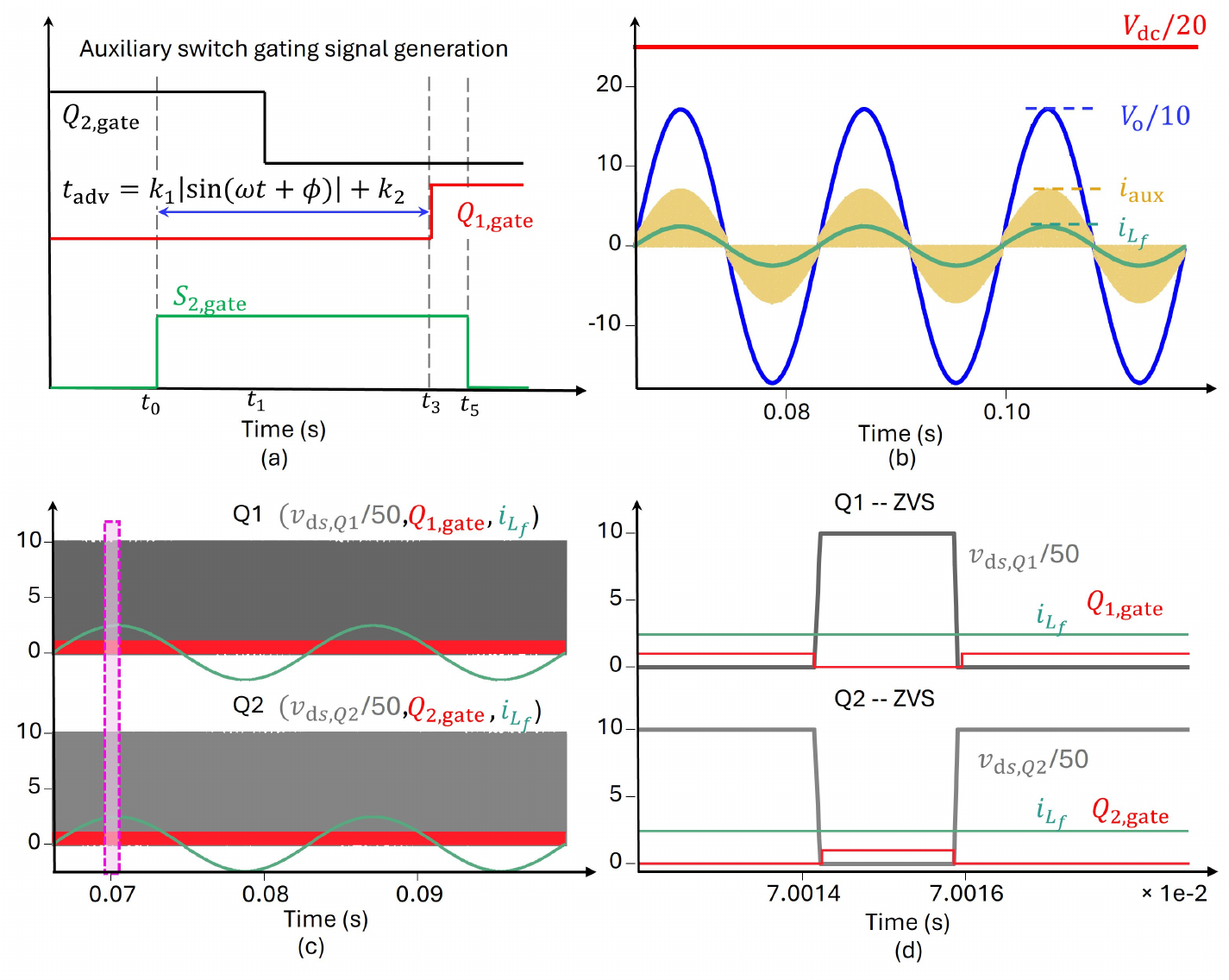}
     \captionsetup{justification=raggedright,
                singlelinecheck=false,
                width=\linewidth}
	\caption{(a) Timing diagram for adaptive scheduling of $t_{\rm adv}$ ; (b) Inverter mode simulation with varying $t_{\rm adv}$ ; (c) Drain-to-source voltages ($v_{\rm ds}$) and gate signals of the main switches ; (d) showing intended ZVS behavior.}
	\label{adaptive_tadv}
\end{figure}

So far, $v_{\rm aux}$ and $t_{\rm adv}$ has been optimized around the nominal buck operating condition as specified in Table-\ref{tab:test_spec}, whereas inverter operation involves a continuously varying load current over the line cycle, making a single fixed $t_{\rm adv}$ less suitable and motivates adaptive scheduling. However, $v_{\rm aux}$ value can be retained in inverter operation as it primarily sets the auxiliary current slope to ensure enough available commutation energy to discharge the main-switch output capacitance $C_{\rm oss}$. The line-cycle current variation can then be accommodated by scheduling $t_{\rm adv}$ while keeping the auxiliary device voltage stress limited to $v_{\rm aux}$. 
It is obvious that higher advance time yields higher loss in the auxiliary circuit. Although, a fixed advance time may ensure reliable commutation at high current, but it becomes inefficient near current zero crossings for inverter applications. Hence, it is imperative to schedule $t_{\rm adv}$ adaptively with the sinusoidal load current so that just enough advance excitation is provided to the auxiliary circuit to achieve the desired soft-switching condition without over engaging the auxiliary path. In this implementation, a sinusoidally varying advance time is used, given by
\begin{align}
     t_{\rm adv} &= k_1\left|{\rm sin}~(\omega t+\phi)\right| +k_2 \nonumber \\
     k_2 &= \frac{2C_{\rm oss}V_{\rm dc}\omega_0}{{\rm sin}~(\omega_0t_{\rm dead,min})} \frac{L_{\rm aux}}{v_{\rm aux}} \nonumber \\
     k_1+k_2 &= i_{\rm aux,pk}\frac{L_{\rm aux}}{v_{\rm aux}}
\end{align}
where, $k_1$ reflects the load-current dependence through $i_{\rm aux,pk}$ [equation (\ref{iaux_pk})], and $k_2$ is the minimum advance time required to ensure the minimum $i_{\rm aux,pk}$ needed to discharge the $C_{\rm oss}$ of the main switches and achieve ZVS, and $\phi$ accommodates the power factor. However, for this article, only unity power factor case has been considered for simulation and experimentation purposes. Fig.\ref{adaptive_tadv}(a) shows the timing diagram for generating the auxiliary gating signal. Fig.\ref{adaptive_tadv}(b) shows inverter-mode simulation results, where $i_{\rm aux}$ varies sinusoidally by adjusting $t_{\rm adv}$ with the load current while maintaining a minimum $i_{\rm aux,pk}$ near the current zero crossings. Fig.\ref{adaptive_tadv}(c) shows the $v_{\rm ds}$ waveforms and gate signals for the main switches $Q_1$ and $Q_2$. Fig.\ref{adaptive_tadv}(d) shows the zoomed view of the area highlighted in pink in Fig.\ref{adaptive_tadv}(c) and confirms intended ZVS for both main switches. This approach also improves efficiency robustness against dynamic operating-point shifts because $k_2$ enforces a minimum commutation-energy margin, while $k_1$ appropriately scales the $t_{\rm adv}$ with the load current to avoid excess circulating current.

\subsection{Power loss in the main circuit :}

The loss expended in the main circuit is mainly contributed by the switching loss in the half-bridge, conduction loss due to the MOSFET, and other circuit parasitic resistances, and the main filter inductor core loss. Each of them are described below. 
\subsubsection{Switching loss (for hard switching case)}

Switching loss for the main converter switches $Q_1$ and $Q_2$ is obtained from the datasheet of the employed SiC device $\rm C3M0016120K$ by Wolfspeed \cite{Sic_C3M0016120K}.  Using Fig.~$23$ and Fig.~$25$ of \cite{Sic_C3M0016120K}, the turn-on and turn-off energies, denoted as $E_{\rm on}$ and $E_{\rm off}$, are finally properly scaled to our operating condition, i.e, input voltage of $500~V$, average output current $I_{L_f} = 2.63~A$ and gate resistance of $6~\Omega$. The current through the top switch $Q_1$ is $DI_{L_f}$ and that of $Q_2$ is $(1-D)I_{L_f}$, where $D=0.4$ is the operating duty ratio.
As one of the two switches always experiences natural ZVS even without any auxiliary ZVT circuit, the total switching loss for both switches can be calculated as, 
\textcolor{black}{
\begin{align}
E_{\rm on} \approx 0.156~\,{\rm mJ} ~~~~~;~~~~ E_{\rm off} \approx 0.01~\,\rm mJ \nonumber\\
    P_{sw,\rm hard~switching} = \,f_{sw}\,(E_{\rm on}\,+2\,E_{\rm off}) = 17.6~W
\end{align}
}
 \subsubsection{Switching loss (for soft switching case)}
When the ZVT circuit is engaged, both the switches $Q_1$ and $Q_2$ achieve ZVS during turn-on, which eliminates the associated turn-on energy dissipation. However, the switches still undergo hard turn-off, and even with the ZVT circuit, the turn-off losses must be taken into account.
\begin{equation}
    P_{sw,\rm soft~switching} = 2\,f_{sw}\,E_{\rm off}\,\approx~2~W
\end{equation}

\begin{figure}[t]
\centering
  \includegraphics[width=\linewidth]{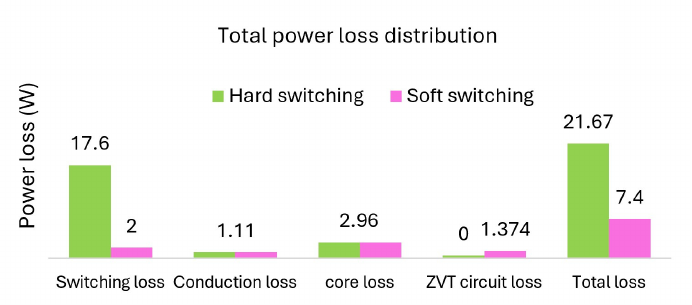}
  \caption{ \textcolor{black}{Power loss distribution in the overall converter with and without the ZVT circuit (both hard and soft switching cases).}}
  \label{fig_main_loss}
\end{figure}

\subsubsection{Conduction loss}
The conduction loss in the main converter is due to the on-resistance of both the switches and the measured dc resistance ($R_{{\rm dc},\, L_f} = 138.6~{\rm m\Omega}$) of the inductor $L_f$. 
But, at $100~\rm kHz$ the copper AC effects, such as skin-depth, can make inductor winding loss non-negligible beyond a pure DC resistance-based estimate. Skin-depth $(\delta)$ for copper at $100~\rm kHz$ can be calculated as, 
\begin{equation}
    \delta = \sqrt{\frac{\rho}{\pi f_{sw} \mu_0}} = 0.209~\rm mm
\end{equation}
where, $\rho = 1.72\times 10^{-8} ~\Omega.\rm m$ is the electrical resistivity and $\mu_0 = 4\pi\times10^{-7} H/\rm m$ is the permeability in free space. For the main inductor windings, the measured radius of the wire is $r=0.675~\rm mm.$ As, $\delta<<r$, current mainly flows through an outer shell of thickness $\delta$ offering AC resistance of, 
\begin{equation}
    R_{ac,L_f} = \frac{r}{2\delta}~R_{{\rm dc},\, L_f} \approx 224 ~\rm m\Omega
\end{equation}
As per Fig.~6, from the datasheet \cite{Sic_C3M0016120K}, the $R_{\rm ds, on}$ at $80^\circ~\rm C$ junction temperature is found to be $20~{\rm\, m\Omega}$. The top switch, $Q_1$, carries the current for the duration $D\,T_{sw}$, while the bottom switch, $Q_2$, is on for $(1-D)\,T_{sw}$ duration. The main inductor carries an average current of $I_{L_f} = 2.63~A$. Considering $20\,\%$ ripple in the inductor current, the total conduction AC and DC resistance related conduction loss is calculated as, 
\begin{align}
    I_{{\rm RMS},\,ac} &= \frac{\Delta I_{L_f}}{\sqrt{3}}\nonumber\\
    P_{\rm cond,\, main} & = I^2_{L_f}\,(R_{\rm ds,\,on}\,+\,R_{{\rm dc},L_f}) \nonumber\\
    &+  I^2_{\rm RMS, ac}\,R_{ac,L_f}  = 1.11~W
\end{align}

\subsubsection{Main inductor core loss}
The main inductor $L_f$ carries the average load current $I_{L_f} =2.63~A$. Considering $20\,\%$ ripple, the flux density in the inductor core can be calculated as, 
\begin{equation}
    \Delta B = \frac{L_f\,\Delta I_{L_f}}{N\,A_e} = 64.5~\rm mT
\end{equation}
\textcolor{black}{Where, $N = 60$ is the number of turns, and $A_e = 353~{\rm mm^2}$ for $\rm 3C92-E55/28/21$ ferrite core. The effective core volume is $V_e = 44000~\rm mm^3$.} From the datasheet \cite{3c92}, using the volumetric power loss density ($P_v$) curve, the power loss per unit volume corresponding to $\Delta B = 64.5~\rm mT$ is found to be $P_v\,(64.5~\rm mT) = 33.67~kW/m^3$. For winding purposes, we had to use two such cores.
The complete power dissipated over the total core volume can be calculated as 
\begin{equation}
    P_{L_f} = P_v\,(61.3~{\rm mT})\times 2\,V_e = 2.96~W 
\end{equation}

\begin{figure}[t]
	\centering
	\includegraphics[width=\linewidth]{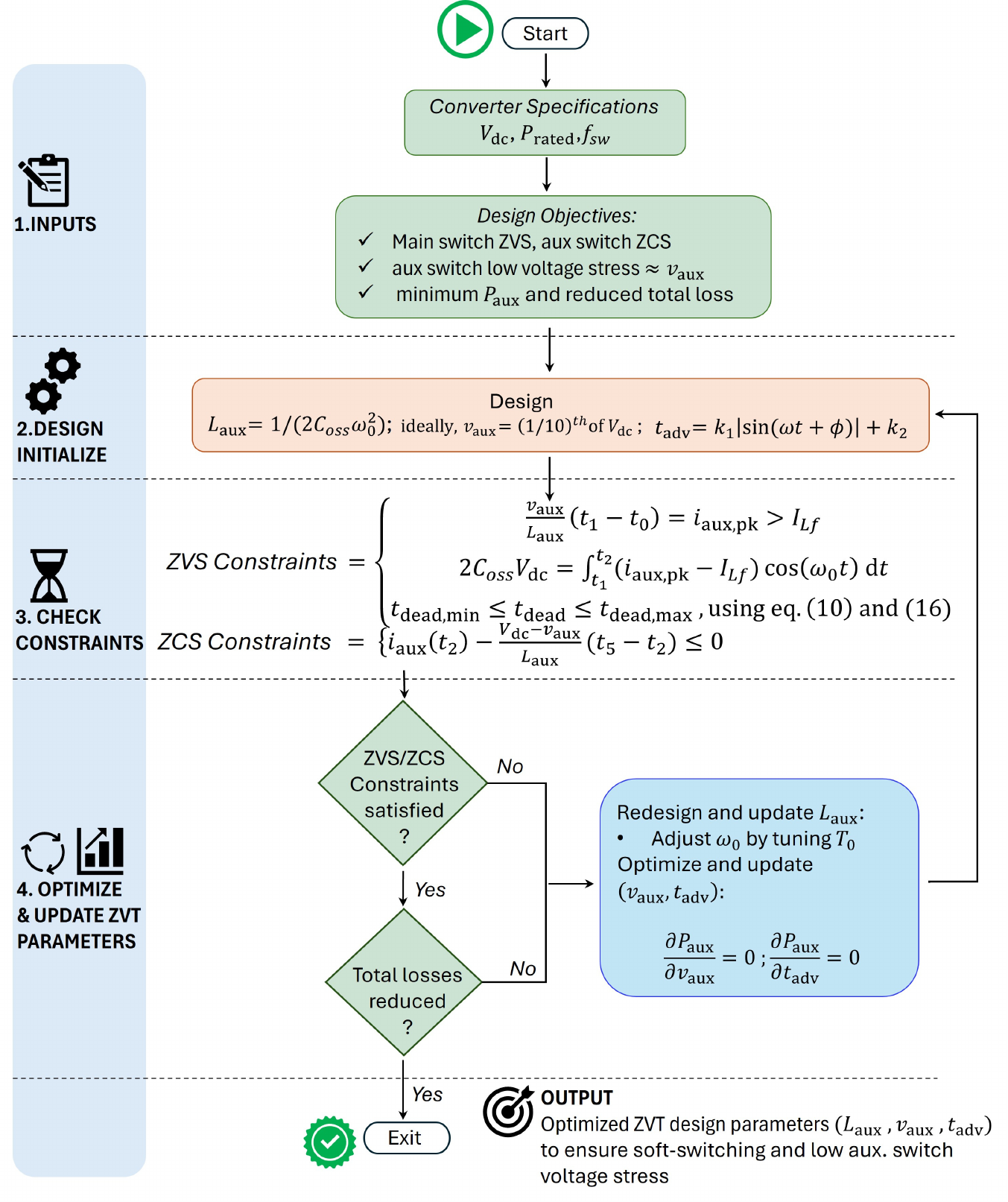}
    \captionsetup{justification=raggedright,
                singlelinecheck=false,
                width=\linewidth}
	\caption{\textcolor{black}{Flow chart for the design of auxiliary components and timings for the proposed AARCP converter.}}
	\label{flowchart}
\end{figure}

The analytical loss model mostly accounts for all the major losses that are incurred in the converter while some additional losses were observed in the experimental prototype are likely arising from miscellaneous parasitic effects, stray capacitance, and other non-idealities. Fig.~\ref{fig_main_loss} shows the complete breakdown of all power losses in the overall converter both with and without soft switching, using the analytical model. \textcolor{black}{For the hard switching case, the switching loss is the single largest component responsible for $\approx 71\,\%$ of all the losses. The above analysis clearly demonstrates that the introduction of the proposed ZVT circuit can reduce the switching loss by $\approx 80\,\%$} at a minimal cost of auxiliary loss. As the conduction and core loss components almost remain similar during both cases, the proposed ZVT circuit can help shrink the total power loss and improve the overall efficiency of the converter. Fig.\ref{flowchart} shows a detailed flowchart for the design of auxiliary components and associated timings for the proposed AARCP converter.

\begin{table*}[t]
    \centering
    \begin{threeparttable}
\captionsetup{justification=centering, labelsep=newline}
\renewcommand{\arraystretch}{1.1}
\caption{\footnotesize{\textsc{Comparison amongst classical ARCP and proposed AARCP}}} 
    \label{ARCPvsAARCP}
    {\color{black}
    \begin{tabular}{lllc}
        \hline
        \hline
        \textbf{Features} & \textbf{Classical ARCP} & \textbf{Proposed AARCP} & \textbf{Remarks\textsuperscript{\S}}\\
        \hline  
        Auxiliary switch voltage blocking & $V_{\mathrm{dc}}/2$\ & $v_{\mathrm{aux}}$\,(substantially lower) & \checkmark \checkmark \\
        
        Impact of increasing DC link voltage & Propotional increase in aux. switch voltage stress & no impact & \checkmark \checkmark\\
        
        Requires Split DC bus Capacitor & Yes & No & \checkmark\\
        
        Requires auxiliary power supply & No & Yes & $\times$\\
        
        Capacitor charge balance control & Yes & No & \checkmark\\
      
        Nature of Auxiliary current & Pulsed & Pulsed & same in both\\
        
        Peak current stress in auxiliary switch & Lower & Higher & $\times$\\

        Aux. MOSFET output capacitance loss & Higher\, (since higher blocking voltage) & Lower & \checkmark \checkmark\\
            
        High voltage diode & No & Yes & $\times$\\
            
        Strict timing constraint & No & Yes & $\triangle$\\
        \hline
        \hline
    \end{tabular}
    }
    \vspace{-1pt}
\begin{tablenotes}[flushleft]
\scriptsize
\item[\S] \checkmark \checkmark — major advantages \checkmark — advantages $\times$ — shortcomings $\triangle$ — manageable trade-off for proposed AARCP as compared to classical ARCP.
\end{tablenotes}
\end{threeparttable}
\end{table*}
\vspace{-6pt}
\subsection{Proposed AARCP vis-\`a-vis Classical ARCP}
Classical ARCP converter introduced in \cite{ARCP} remains the primary inspiration for the AARCP architecture proposed here. It preserves the core ARCP commutation concept by using auxiliary switches and producing a pulsed auxiliary current. The main distinction is the way voltage stress is allocated. In the classical ARCP, the auxiliary switch must block roughly half of the DC-link voltage, so its stress increases with the DC-link level. In the proposed AARCP, the auxiliary switch blocks only a low and fixed auxiliary voltage $v_{\rm aux}$. The value of $v_{\rm aux}$ is a flexible design parameter that can be optimized, and typically it can as low as one-tenth of $V_{\rm dc link,max}$. This enables the use of a substantially lower-voltage device with reduced on-resistance. It also reduces the energy stored in the auxiliary MOSFET output capacitance ($C_{\rm oss,aux}$), thereby reducing capacitive turn-on loss as calculated using equation (\ref{MOSFET_Coss_loss}). The proposed AARCP also avoids the need for a split DC bus capacitor and the associated capacitor charge-balance control. This improves practicality and scalability as the DC-link voltage increases. The key concept here is that ARCP has a fixed source of $V_{\rm dc}/2$ for the auxiliary circuit, while the AARCP makes this a significantly lower voltage, but more importantly, also makes it a flexible design parameter that can be optimized for the given converter specifications, switching frequency and performance objectives leading to reduced losses in the auxiliary circuit. \\
\begin{figure}[t]
	\centering
	\includegraphics[width=\linewidth]{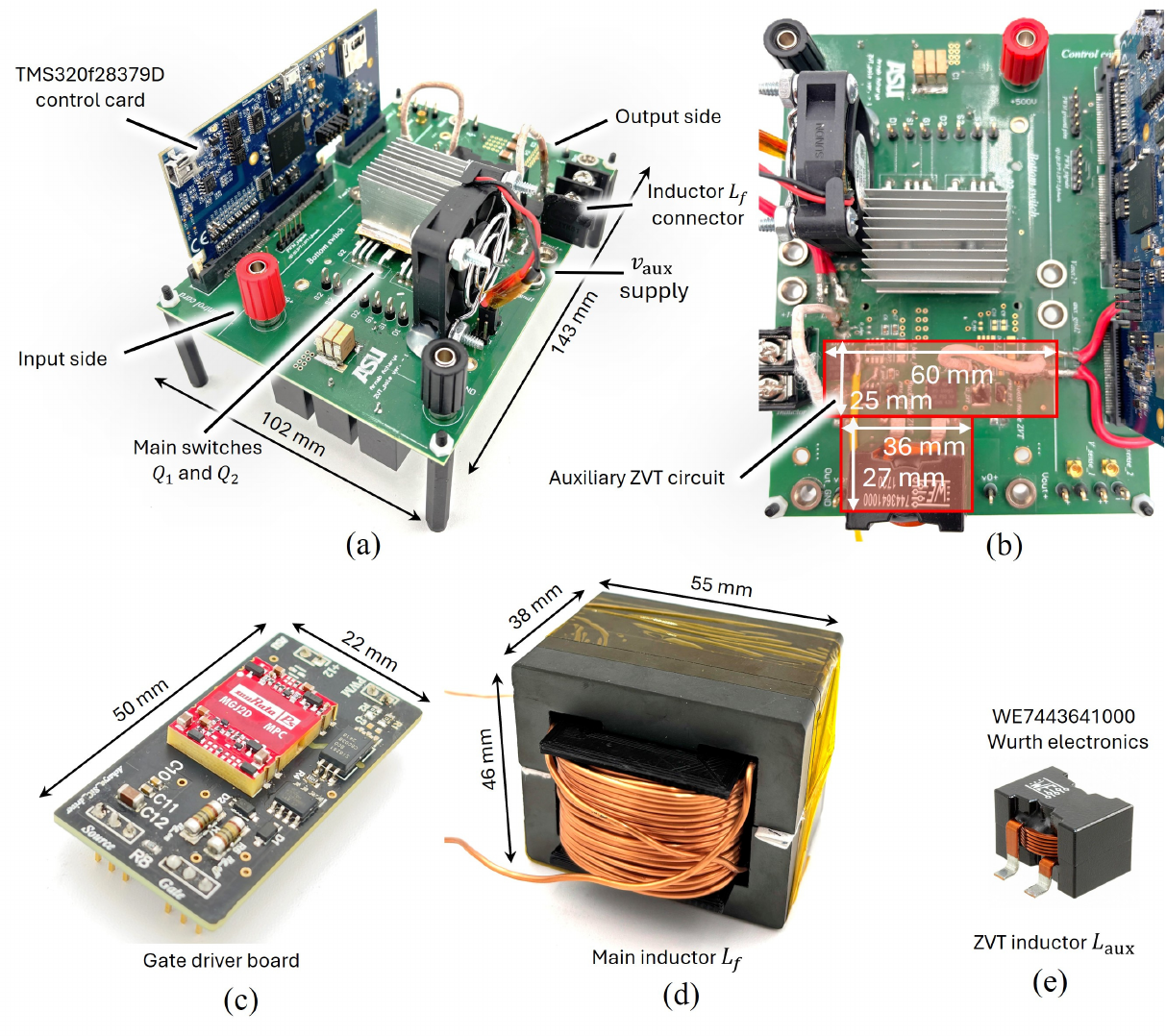}
    \captionsetup{justification=raggedright,
                singlelinecheck=false,
                width=\linewidth}
	\caption{(a) $500~W$ prototype of the proposed AARCP converter ; (b) \textcolor{black}{showing component placement,  and the footprint of the added ZVT circuit} ; (c) Gate driver board for driving the main switches ; (d) The filter inductor $L_f$ wound on a $3C92$ E-type ferrite core ; (e) ZVT inductor $L_{\rm aux}$.}
	\label{hardware}
\end{figure}
\begin{figure*}[h]
	\centering
	\includegraphics[width=\textwidth]{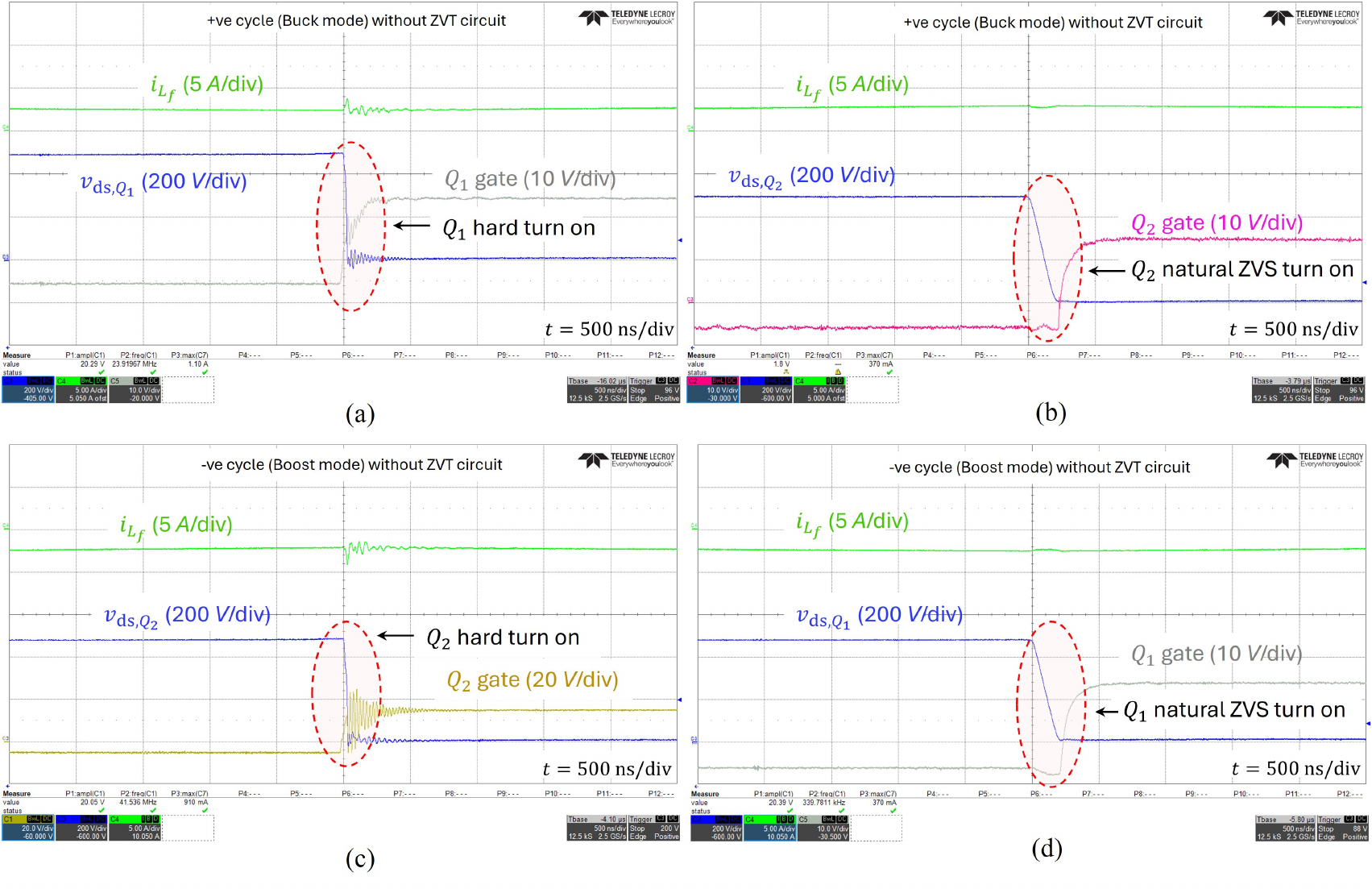}
     \captionsetup{justification=raggedright,
                singlelinecheck=false,
                width=\textwidth}
	\caption{Experiemental results for hard switching case - (a) hard switching for top switch $Q_1$ for positive cycle (buck mode of operation) ; (b) Natural ZVS of the bottom switch $Q_2$ under buck mode of operation ; (c) Hard switching for the bottom switch $Q_2$ for boost mode representing negative current case ; (d) Natural ZVS of top switch $Q_1$ for boost mode.}
	\label{hard_sw_result}
\end{figure*}
These benefits are accompanied by trade-offs. For AARCP, the auxiliary path can experience higher peak current stress and longer conduction time as compared to the classical ARCP since $v_{\rm aux}<<V_{\rm dc}$, which results in higher auxiliary RMS current.The voltage rating for the diode is increased compared to ARCP. The commutation timing constraint is more stringent because the auxiliary current falling slope is steeper, i.e., $\displaystyle \frac{V_{\rm dc}-v_{\rm aux}}{L_{\rm aux}}$. This constraint remains practically manageable through proper design and gating coordination using fast and high-resolution microcontroller units such as $\rm TMS320F28379D$ from Texas Instruments. The proposed approach accepts these design trade-offs in exchange for the substantial reduction of voltage stress. It also provides improved scalability and loss-related advantages. \\
The ARCP requires two back-to-back high voltage switches (typically rated for full DC link voltage).  If MOSFETs are used, the body diodes mostly provide the required reverse conduction, but they have higher forward drop and poor dynamic characteristics, and may necessitate use of external bypass, high voltage diodes.  If IGBTs are used, two external high voltage diodes are always needed. Proposed AARCP requires two low-voltage switches and two high voltage diodes. Hence, in many cases, the requirement on the number of switches/diodes is the same, but AARCP has the advantage of significantly lower switch voltage rating. In terms of the voltage sources needed for the resonant commutation, ARCP requires two sources at $V_{\rm dc}/2$ which are conveniently realized through split capacitors across the DC link.  However, voltage balancing needs to be achieved by control and the high resonant current pulses flow through this large voltage ($V_{\rm dc}/2$).  For AARCP, two auxiliary voltages of very small magnitude (flexible, typically $1/10^{th}$ of the DC link) are needed, which are realized by a small, isolated DC/DC converter (flyback, for example) with two outputs.  The rating of this converter can be as low as $5\%$ of the main converter.  The number of auxiliary sources is just two regardless of the number of power poles for single-phase or three-phase inverters.
Table-\ref{ARCPvsAARCP} highlights the advantages, shortcomings, and similarities of the proposed architecture as compared to classical ARCP.

\section{Experimental Results and Discussion }\label{exp_result}

  \begin{figure*}[h]
	\centering
	\includegraphics[width=\textwidth]{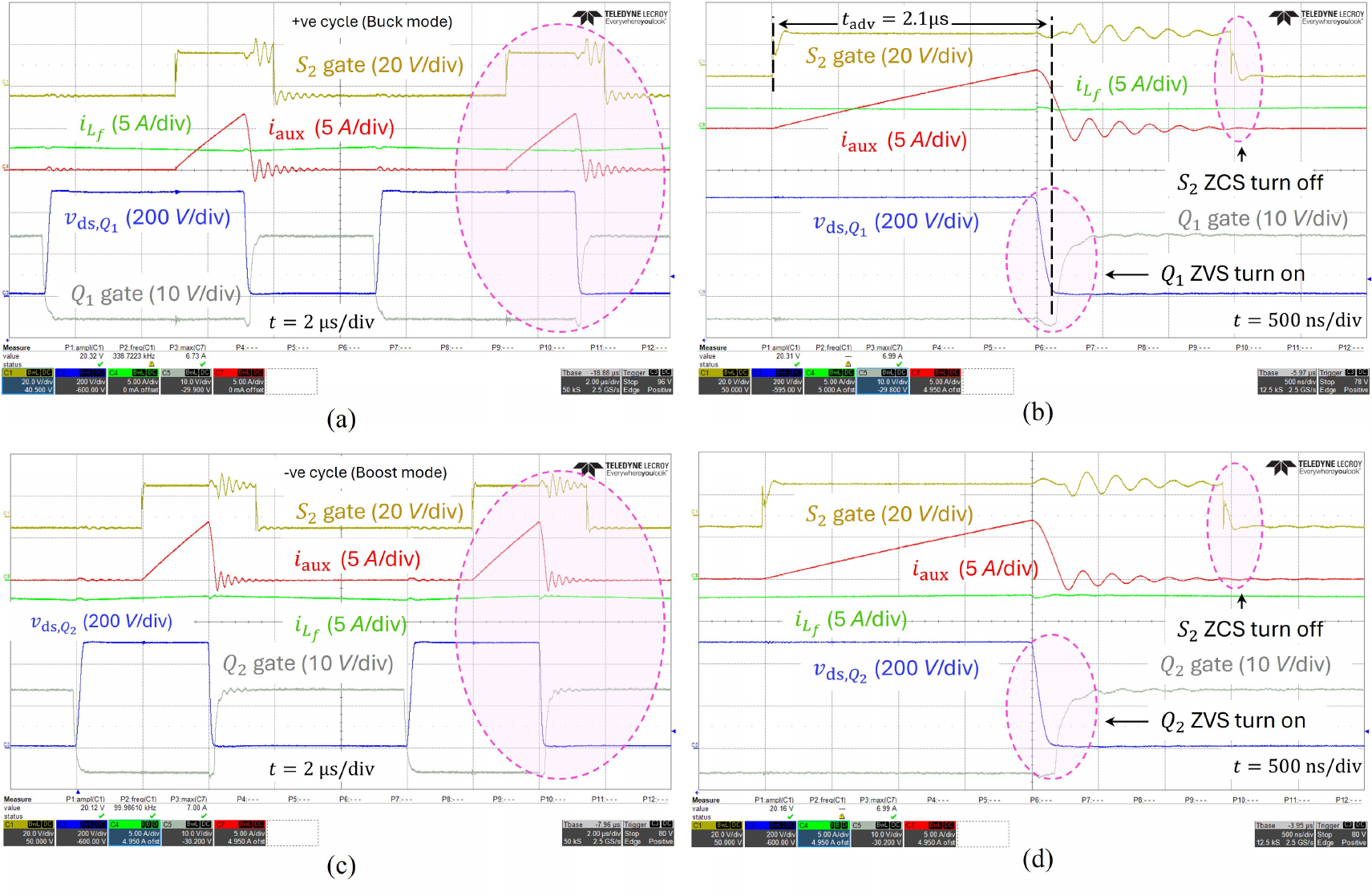}
    \captionsetup{justification=raggedright,
                singlelinecheck=false,
                width=\textwidth}
	\caption{Experiemental results for ZVT-based soft switching case - (a) Soft switching for both top and bottom switches $Q_1$ and $Q_2$ for buck mode ; (b) Zoomed version of pink shaded area marked in (a), showing the ZVS turn-on for $Q_1$ and ZCS turn-off for $S_2$ with $t_{\rm adv} = 2.1~\mu s$. ; (c) Soft switching for both top and bottom switches $Q_1$ and $Q_2$ for boost mode ; (d) Zoomed version of pink shaded area marked in (c).}
	\label{ZVT_result_full}
\end{figure*}

 \begin{table}[t]
    \centering
    \captionsetup{justification=centering, labelsep=newline}
\renewcommand{\arraystretch}{1}
\caption{\footnotesize{\textsc{Hardware Specifications}}}
    \begin{tabular}{llll} 
      \hline \hline
        \textbf{Circuit} &  \textbf{Parameter} & \textbf{Symbol} & \textbf{Value}\\ \hline
    Design specification &  Filter inductor & $L_f$ & $2.6~\rm mH$ \\
         &  Frequency & $f_{sw}$ & $100~\rm kHz$ \\
            
           Buck mode & Input voltage & $V_{\rm dc}$ & $500~V$ \\
           &  DC Output voltage & $V_o$ & $200~V$ \\
           
           Boost mode & Input voltage & $V_{\rm dc}$ & $200~V$ \\
           &  DC Output voltage & $V_o$ & $500~V$ \\
           
           Inverter mode &  DC link voltage & $V_{\rm dc}$ & $500~V$ \\
            &  AC Output voltage & $V_o$ & $120~V ~({\rm RMS})$ \\
            
        ZVT Circuit &  Auxiliary voltage & $v_{\rm aux}$ & $50~V$ \\
         &  Auxiliary inductor & $L_{\rm aux}$ & $10~\rm \mu H$ \\
         &  Advance time  & $t_{\rm adv}$ & $2.1~\mu s$ \\
         \hline \hline
    \end{tabular}
    \label{tab:test_spec}
\end{table}

A $500~W$ laboratory prototype was constructed in accordance with the specifications in Table-\ref{tab:test_spec} to validate the proposed ZVT-based soft-switching architecture. Wolfspeed’s $1200~V$ SiC device, $\rm C3M0016120K$, serves as the main-converter switch. Fig.~\ref{hardware}(a) shows the soft-switched power pole, and \textcolor{black}{Fig.~\ref{hardware}(b) shows the component placement, and the footprint of the added ZVT circuit.}
Fig.~\ref{hardware}(c) shows the gate driver board designed to drive the SiC switches. $\rm IXDN609SI$, an IXYS driver with $\rm MGJ2D121505MPC-R7$, a Murata isolated power supply is used to generate $+15~V/-5~V$ supply rails. The filter inductor is hand-wound on a $\rm 3C92$ E-type ferrite core from Ferroxcube, as shown in Fig.~\ref{hardware}(d). The auxiliary circuit uses $\rm WE7443641000$ from $\rm W\ddot{u}rth~electronics$ with $10~\mu {\rm H}$ inductance and a DC resistance of $2.64~\rm m\Omega$ as shown in Fig.\ref{hardware}(e). $\rm SQJ20EP$ from Vishay and $\rm STPSC10065DLF$ from ST Microelectronics \cite{aux_Diode} are used as the auxiliary switch and diode, respectively. The auxiliary supply $v_{\rm aux}$ is derived from a bench-top power supply. The prototype is operated at a switching frequency of $100~\rm kHz$, and gate pulses are generated by $\rm TMS320F28379D$ from Texas Instruments' $C-2000$ Micro Controller Unit (MCU) line.
Converter efficiency is measured using a Yokogawa $\rm WT500$ power analyzer. The positive-current test case, where current leaves the pole, is demonstrated in buck mode, while the boost mode represents the negative current case, current entering the pole with the input and output side flipped. \textcolor{black}{Subsequently, AC operation is presented by reconfiguring the same DC-DC power pole as a half-bridge inverter, followed by a detailed discussion on the corresponding harmonic performance and auxiliary-device blocking voltages}. Collectively, they corroborate the efficacy of the proposed soft-switching topology. 
\vspace{-4pt}
\subsection{Hard switching case:}
 Fig.~\ref{hard_sw_result}(a) and (b) illustrate buck-mode operation for $I_{L_f} = 2.63~A$, without the auxiliary ZVT circuit for the top switch $Q_1$ and the bottom switch $Q_2$. In Fig.~\ref{hard_sw_result}(a), the pronounced overlap between the drain-to-source voltage and the gate voltage, highlighted by the red circle, indicates a hard turn-on of $Q_1$. The steep fall of the voltage $v_{{\rm ds}, Q_1}$ and the accompanying ringing further confirm rapid dissipation of the energy stored in the output capacitance through the MOSFET channel. By contrast, the bottom switch $Q_2$ turns on under a naturally favorable zero-voltage condition; its voltage $v_{{\rm ds}, Q_2}$ exhibits a smooth decay with negligible ringing because the MOSFET output capacitor was discharged prior to the application of the gate pulse.  Fig.~\ref{hard_sw_result}(c) and (d) shows the hard-switched results for the boost mode of operation with $I_{L_f} = -2.63~A$, where $Q_2$ is hard switched and $Q_1$ naturally turns on with ZVS. 

 \subsection{Soft switching case:}

Fig.\ref{ZVT_result_full}(a) and (b) present full-converter waveforms in buck mode with the auxiliary ZVT circuit, under operating conditions similar to the hard-switched case. A bench-top supply provides the auxiliary source, set to $v_{\rm aux}=50~V$. In Fig.\ref{ZVT_result_full}(a), the falling edge of $v_{{\rm ds}, Q_1}$ marks the turn-on of $Q_1$, while the subsequent rise indicates the turn-off of $Q_1$ concurrent with the turn-on of $Q_2$. Both transitions exhibit smooth edges with negligible ringing, confirming that the MOSFET output capacitances were pre-discharged for both $Q_1$ and $Q_2$. Fig.\ref{ZVT_result_full}(b) enlarges on the pink-shaded interval highlighted in Fig.\ref{ZVT_result_full}(a). During this interval, the ZVT network injects an auxiliary current $i_{\rm aux}$ with a peak of $\approx 7~A$ for a brief duration of $2.2~\mu s$ (approximately $22\,\%$ of the switching period). The auxiliary inductor $L_{\rm aux}$ resonates with the MOSFET output capacitors and discharges that of $Q_1$, thereby enabling ZVS at turn-on. The advance time is $t_{\rm adv}=2.1~\mu s$.
\textcolor{black}{The oscillation observed in the gate-to-source voltage of auxiliary switch $(V_{gs,S_2})$ occurs after $i_{\mathrm{aux}}$ has decayed and begins to oscillate. At this stage, diode $D_2$ establishes its blocking state by charging the diode junction capacitance $C_{j, D_2}$. In this interval, resonance between $L_{\mathrm{aux}}$ and the junction capacitance of $D_2$ produces a small oscillatory current, which flows through the common source inductance of $S_2$ (a combination of package inductance and PCB inductance) and is reflected in the measured gate-to-source voltage. The effect is further accentuated by the absence of a Kelvin-source terminal for the auxiliary MOSFET and by non-negligible PCB source inductance; however, the measured gate voltage remains within the device limits and safely above the threshold voltage.} 
After $i_{\rm aux}$ decays to zero and residual ringing subsides, the auxiliary switch $S_2$ turns off at zero current, achieving ZCS turn-off.
Fig.\ref{ZVT_result_full}(c) and (d) show the corresponding results for boost mode with the auxiliary ZVT circuit. In the boost operation, the top switch $Q_1$ attains natural ZVS, whereas the bottom switch $Q_2$ requires a favorable condition engineered by the ZVT network. The injected $i_{\rm aux}$ establishes this condition: $L_{\rm aux}$ resonates with the MOSFET output capacitors, discharging that of $Q_2$ and momentarily driving the corresponding MOSFET body diode into conduction. The smooth rise of $v_{{\rm ds}, Q_2}$ in Fig.\ref{ZVT_result_full}(c) substantiates the natural ZVS turn-on of $Q_1$. It should be noted that the proposed method injects a pulsed $i_{\rm aux}$; for applications with extremely stringent EMI requirements, this characteristic may impose constraints. Moreover, the proposed approach provides relief only during the turn-on transition, and the converter must therefore accommodate the associated turn-off losses.

 \begin{figure*}[t]
	\centering
	\includegraphics[width=\textwidth]{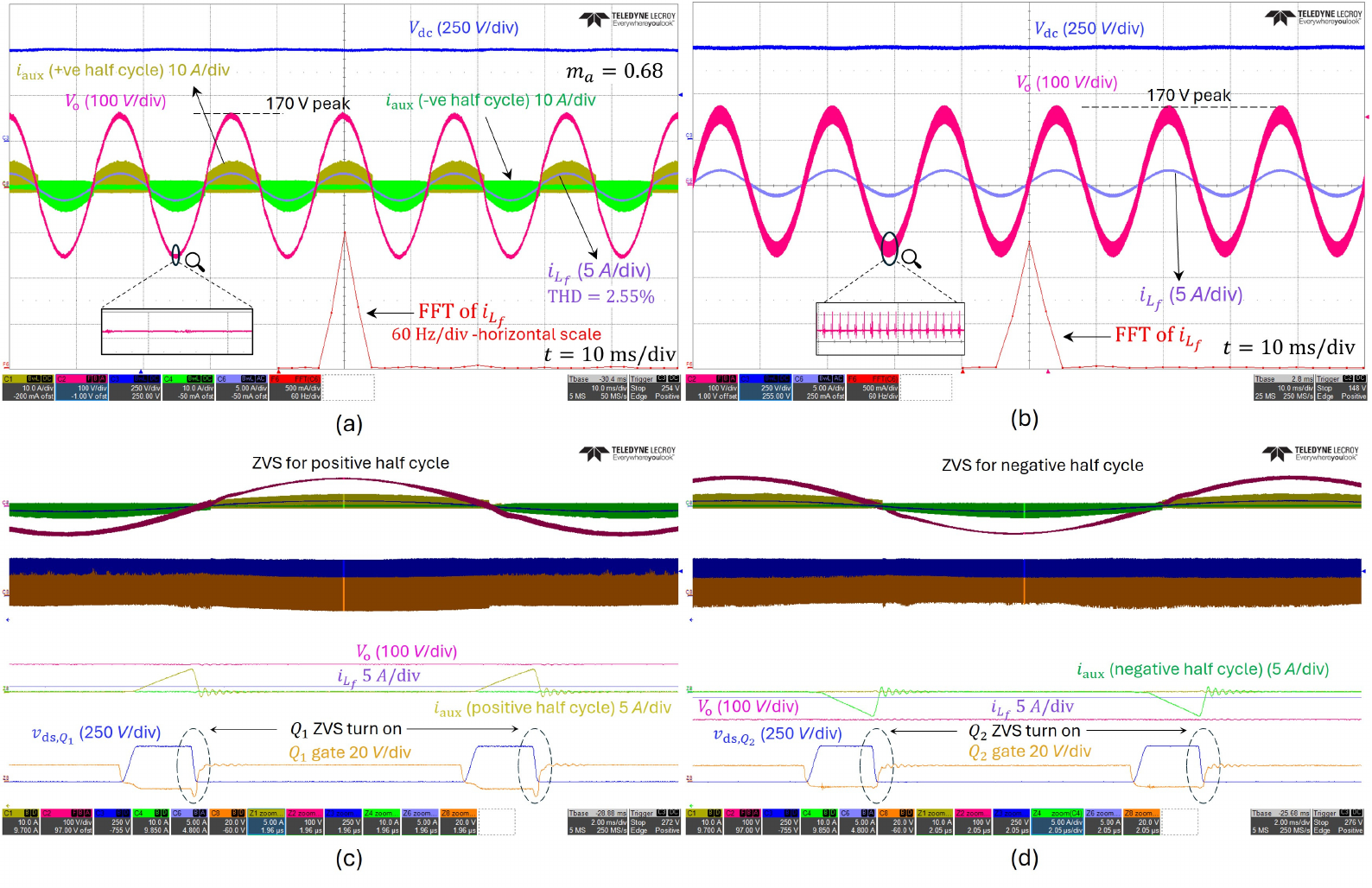}
    \captionsetup{justification=raggedright,
                singlelinecheck=false,
                width=\textwidth}
	\caption{\textcolor{black}{Inverter operation at unity power factor (UPF) showing (a) with the proposed ZVT circuit (b) operation without the ZVT circuit (c) ZVS for positive half cycle (d) ZVS for negative half cycle.}}
	\label{inv_op}
\end{figure*}

\begin{figure}
    \centering
    \includegraphics[width=\linewidth]{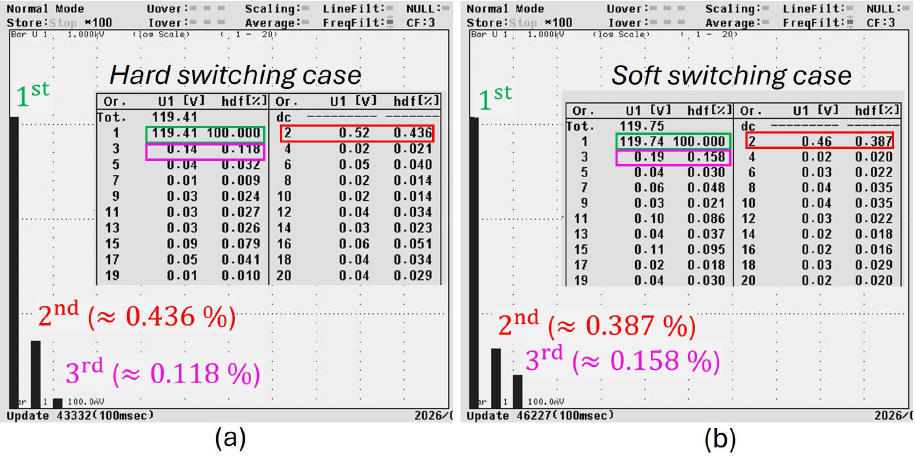}
    \captionsetup{justification=raggedright,
                singlelinecheck=false,
                width=\linewidth}
    \caption{\textcolor{black}{Harmonic spectrum comparison for both (a) hard switching case and (b) Proposed AARCP-based soft switching case.}}
    \label{harmonic_comp}
\end{figure}

  \begin{figure*}[h]
	\centering
	\includegraphics[width=\textwidth]{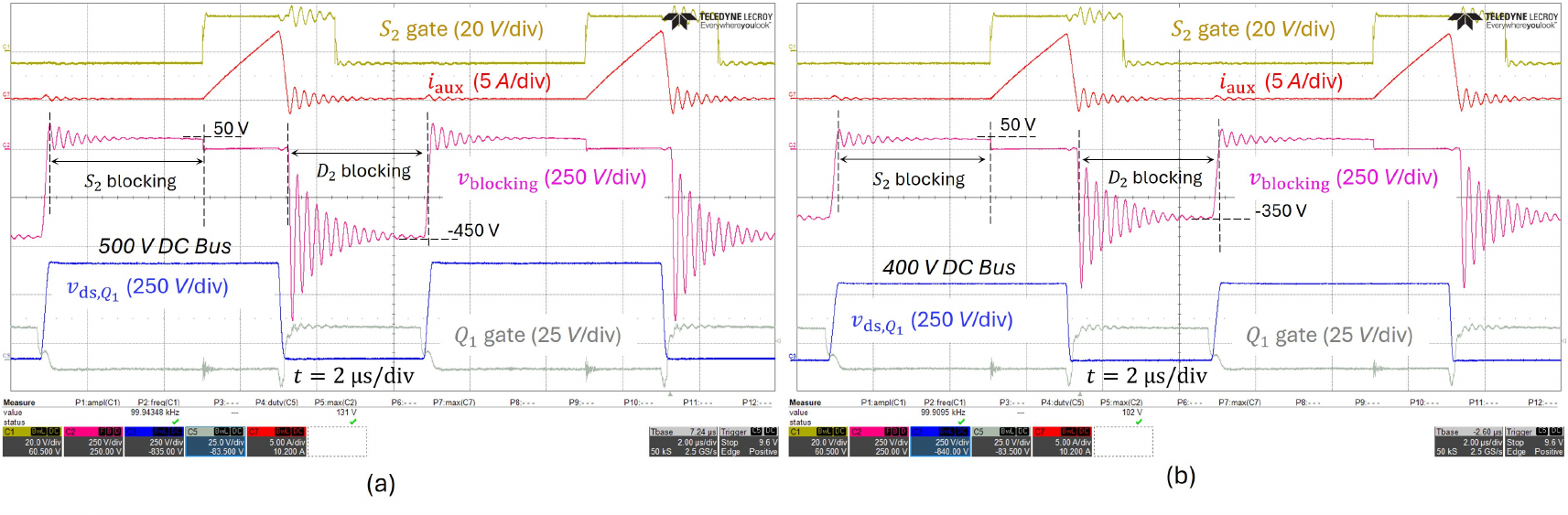}
	\caption{Auxiliary branch blocking voltages of switch $S_2$ and diode $D_2$ for both (a) 500 V and (b) 400 V DC bus.}
	\label{aux_sw_blck}
\end{figure*}

  \begin{figure*}[t]
	\centering
	\includegraphics[width=\linewidth]{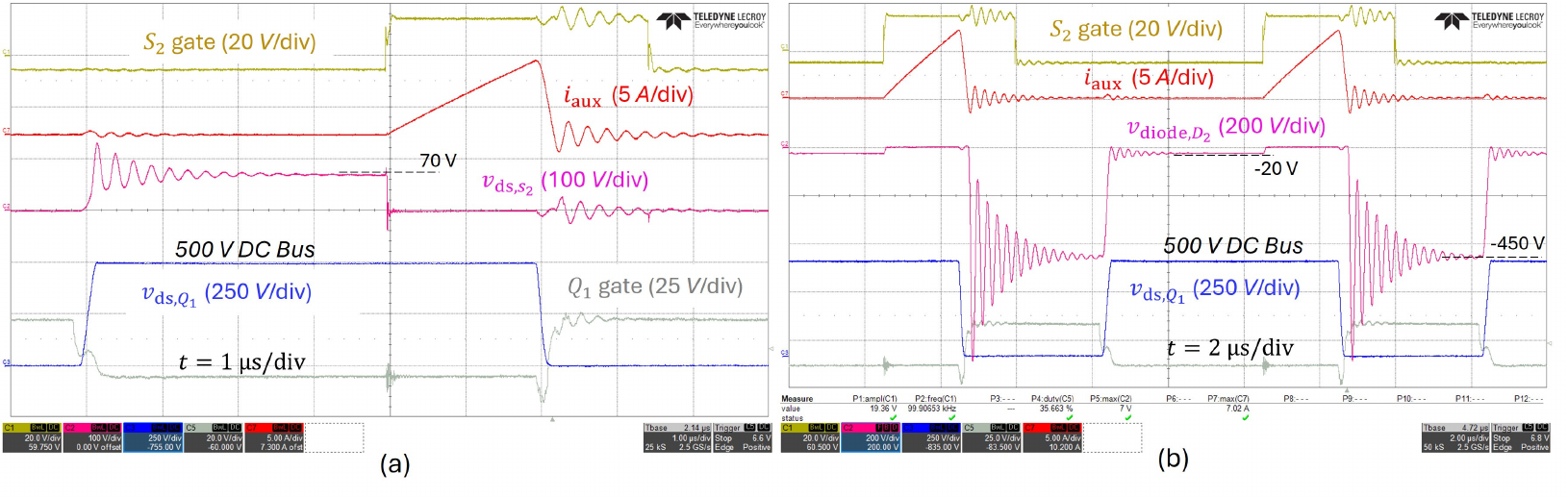}
	\caption{Actual individual voltage stress of (a) the auxiliary switch $S_2$ and (b) the auxiliary diode $D_2$.}
	\label{aux_blck_indvdual}
\end{figure*}
\vspace{-4pt}
\subsection{Inverter operation:}
Fig.\ref{inv_op} illustrates inverter operation with a resistive load. Fig.\ref{inv_op}(a) shows the proposed AARCP operation along with the FFT of the main inductor current $i_{L_f}$. It can be observed that, apart from the fundamental component, the harmonic components are negligible. The .csv file of the current waveform was saved and post-processed using MATLAB to compute the THD, which turns out to be $2.551\%$, which is well within the acceptable limit. This confirms that the proposed commutation scheme does not introduce noticeable distortion in $i_{L_f}$ and therefore preserves THD-compliant current behavior for grid-connected or motor drive applications. Fig.\ref{inv_op}(b) shows the performance of the inverter without the ZVT circuit. 
\textcolor{black}{It can be noted that due to the proposed ZVT-assisted soft switching, the commutation becomes more controlled, which reduces high-frequency voltage spikes and associated ringing at each switching instant, produces a smoother device voltage transition, yielding an overall smoother inverter voltage waveform as shown in Fig.\ref{inv_op}(a). For the hard-switching case, abrupt switching transitions produce pronounced high-frequency voltage spikes and associated ringing at each switching instant, as shown in Fig.\ref{inv_op}(b) (zoomed views of $V_o$). These high-frequency components increase the apparent ripple in the output voltage waveform.} As the load current varies over the line cycle, the auxiliary current correspondingly varies sinusoidally in both the positive and negative half cycles, which provides the required commutation energy to achieve ZVS for the appropriate main switch ($Q_1$ during the positive half cycle and $Q_2$ during the negative half cycle). Fig.\ref{inv_op}(c) and Fig.\ref{inv_op}(d) further demonstrate the resulting soft-switching behavior for the positive and negative halves of the line cycle, respectively. 
\vspace{-4pt}
\textcolor{black}{
\subsection{Harmonic performance:}
The Yokogawa $\rm WT500$ power analyzer has been used to obtain the harmonic spectrum for both hard and soft-switched operations, as shown in Fig.\ref{harmonic_comp} (a) and (b) respectively. 
The low-order harmonics measured are very small in both cases, with only minor differences. For instance, the $2^{\rm nd}$ and $3^{\rm rd}$ order components are approximately $0.387\%$ and $0.158\%$ in the soft-switching case, compared to $0.436\%$ and $0.118\%$ in the hard-switching case, respectively. This indicates almost no significant degradation in the output voltage harmonic spectrum due to the proposed AARCP method.
}

\subsection{Auxiliary device voltage stress:}
Fig.\ref{aux_sw_blck} shows the combined voltage stress of the auxiliary switch $S_2$ and diode $D_2$ for DC-bus voltages of $500~V$ and $400~V$. The results indicate that the effective steady-state blocking voltage during $S_2$ blocking mode remains essentially constant and approximately equal to $v_{\rm aux}$ ($50~V$) for the positive polarity for varying DC bus voltages, as expected. The reverse blocking voltage in steady state is $(V_{\rm dc}-v_{\rm aux})$ ($450~V$ and $350~V$ respectively for the $500~V$ and $400~V$ DC bus voltages) as expected. The ringing during the rising part of the waveform is due to the resonance between the auxiliary inductor and the combination of the aux MOSFET output capacitance ($C_{\rm oss,{S_2}}$) and junction capacitance of $D_2$, when the main switch-node voltage transitions from $500~V$ DC bus voltage to zero. The more pronounced ringing during the falling part is due to the resonance between $L_{\rm aux}$ and auxiliary diode junction capacitance ($C_{j,{D_2}}$). These ringing and associated overvoltages are characteristic of similar ZVT circuits \cite{Xia_Raja} and,  in particular, seen in conventional ARCP inverters as well \cite{ARCP_overvoltage}.  Several mitigation methods such as clamp diodes have been proposed for ARCP, which can be adapted for the AARCP if needed, and will form a topic for potential future work. 
A closer look at the individual device blocking voltages ($S_2$ and $D_2$ separately) in Fig.\ref{aux_blck_indvdual}(a) shows that the steady-state blocking voltage of $S_2$ is slightly higher than the nominal $50~V$. This deviation is primarily attributed to the interaction between $C_{j,{D_2}}$ and $C_{\rm oss,{S_2}}$, during the resonance with the auxiliary inductor when the main switch-node voltage transitions from $500~V$ to zero. The deviation depends on the ratio of $C_{j,{D_2}}$ and $C_{\rm oss,{S_2}}$, with a smaller ratio leading to smaller deviations. Suitably placed clamped diode circuitry will address this deviation also along with reducing the transient overvoltages and will be explored in a future work. In this experimental prototype, a $200~V$ MOSFET (part number $\rm SQJ20EP$) is used for $S_2$ to provide sufficient voltage margin.

\subsection{Efficiency measurement:}
\begin{figure}[t]
\centering
  \includegraphics[width=\linewidth]{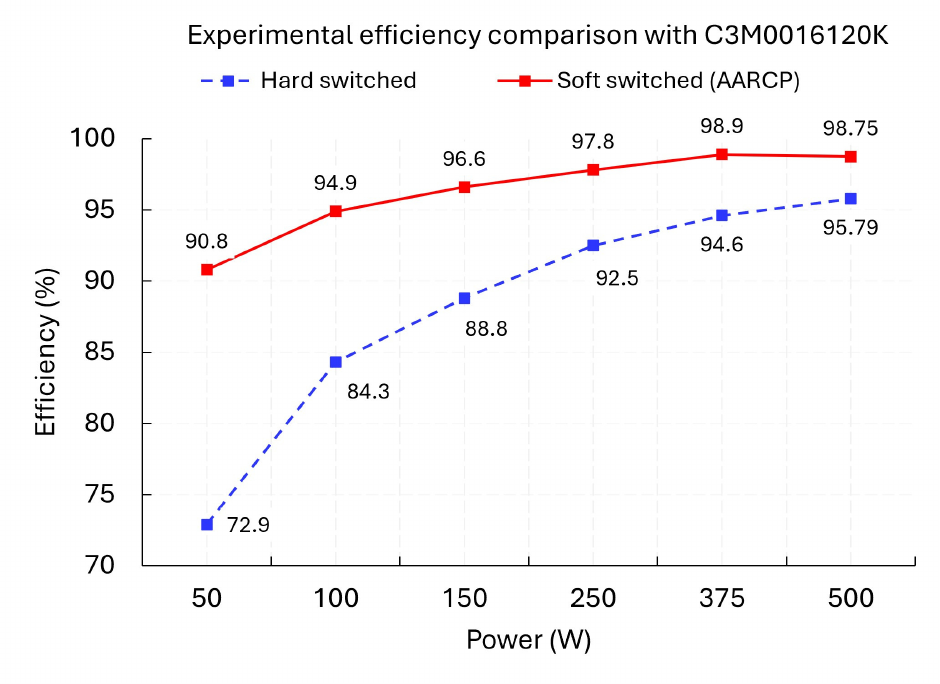}
  \captionsetup{justification=raggedright,
                singlelinecheck=false,
                width=\linewidth}
  \caption{Experimental efficiencies with the device $\rm C3M0016120K$ measured across different loading conditions using Yokogawa power analyzer WT500 for both hard switching case and soft-switching case.}
  \label{fig_eff_comp}
\end{figure}
Fig.~\ref{fig_eff_comp} highlights the measured experimental efficiencies for a single power pole for both the hard-switched baseline and the proposed soft-switched AARCP converter across different loading conditions of the converter using Yokogawa $\rm {WT500} $ power analyzer. Let, $P_1$ and $P_2$ denote the input and output power, respectively. For the soft switching case, the bench-top power supply provides the ZVT auxiliary voltage source, and hence the corresponding auxiliary power injected ($P_3$), also needs to be accounted for in the efficiency measurement. The total efficiency for the soft switching case ($\eta_{\rm soft}$) is calculated as,
\begin{equation}
    \eta_{\rm soft} = \frac{P_2}{P_1+P_3}
\end{equation}

The AARCP case consistently outperforms the hard-switched case across all operating points. At light load, the improvement is pronounced, where efficiency increases from $72.9\%$ to $90.8\%$ at $50~W$. The AARCP reaches a peak efficiency of $98.9\%$ at $375~W$ and remains at $98.75\%$ at full load of $500~W$, as compared to the hard-switched case attaining $94.6\%$ and $95.79\%$ respectively. There is an approximate $3\,\%$ improvement in overall efficiency at full load, for the chosen device with high $C_{\mathrm{oss}}$.



Ideally, experimental results at high power levels would have clearly validated the advantages of AARCP topology.  However, due to resource limitations and safety considerations, only scaled hardware validation at low power levels could be pursued.  Still, it was desired to experimentally demonstrate the capability of the proposed circuit to achieve ZVS for devices with very high $C_{\mathrm{oss}}$ (typically used at high power levels).  Hence,  $\rm C3M0016120K$ with $R_{\rm ds,on}=16~{\rm m\Omega}$ and $C_{\mathrm{oss}}=230~pF$ was used even for the $500~W$ prototype.  While it accomplished the objective of demonstrating the ZVS capability of AARCP, it made the switching loss for the hard switching comparison case significantly higher.  Hence, to make a fair comparison, an additional design was analytically evaluated and verified through simulation for the same $500~\mathrm{W}$, $500~\mathrm{V}$ dc-link specification using the Wolfspeed $\mathrm{C3M0350120D}$ device for both the AARCP and hard-switching cases. This device has a high $R_{\mathrm{ds,on}}=350~\mathrm{m\Omega}$, which is the highest available in the same device class from the same manufacturer, and a very low $C_{\mathrm{oss}}=20~\mathrm{pF}$. The results show that, even with this low-$C_{\mathrm{oss}}$ device where the hard-switching baseline becomes more favorable, the proposed AARCP topology still provides a significant efficiency advantage, with improvements of $4.03\%$ at $50~\mathrm{W}$ load and $1.21\%$ at $500~\mathrm{W}$.

\footnotesize
\begin{table*}[t]
  \centering
\begin{threeparttable}
\captionsetup{justification=centering, labelsep=newline}
\renewcommand{\arraystretch}{1.1}
\caption{\footnotesize{\textsc{A. Comparison with Other auxiliary circuit based soft-switched topologies}}}
\label{tab:comp}
{\color{black}
 \begin{tabular*}{\textwidth}{@{\extracolsep{\fill}}lllllllll@{}}
    \hline \hline
    Reference & Year &\makecell{Switching \\Frequency} & \makecell{Soft-switching \\ Type} & \multicolumn{2}{c}{\makecell{Total Auxiliary \\ Components \textsuperscript{\S}\textsuperscript{\#}}} & \multicolumn{2}{c}{\makecell{Max. Auxiliary Device \\ Voltage Stress \textsuperscript{\S}}} & \makecell{Peak\\ Efficiency} \\
      & & $(f_{sw})$ & & $S~~~~~$ & $D$ & $S$ ~~~~& $D$ & ~~~~$(\eta)$\\
    \hline
    Proposed Converter    &  $2026$      & $100~\text{kHz}$    & AARCP        & $4$   & $4$       & $v_{\rm aux}$               & $(V_{\rm dc} - v_{\rm aux})$               & $98.70\,\%$\textsuperscript{\ddag}\\ 
    \cite{Dual-Buck-ZVT}  &  $2025$  & $400~\text{kHz}$    & ZVT          & $4$   & $8$       & $V_{\rm dc}$                & $V_{\rm dc}$                               & $97.50\,\%$ \\ 
    \cite{NZVT_H6}        & $2025$   & $100~\rm {kHz}$     & ZVT-H6       & $2$   & $4$       & $V_{\rm dc}/2$              & $V_{\rm dc}/2$                                & $96.50\,\%$ \\   
     \cite{IZVT_H6}       &  $2024$  & $50~\rm kHz$        & ZVT-H6      & $2$   & $4$       & $V_{\rm dc}/2$              & $V_{\rm dc}$                               & $96.37\,\%$\\    
    \cite{ARCP_low_curr}  &  $2023$  & $30~\rm kHz$        & ARCP         & $4$   & $2$       & $V_{\rm dc}$                & not reported                               & $98.35\,\%$\\
    \cite{HF_inv_ZVT}     &  $2023$  & $400~\rm kHz$        & ZVT         & $2$   & $2$       & $<V_{\rm dc}$               & $V_{\rm dc}$                              & $96.20\,\%$\\
     \cite{flyback_ZVT}   &  $2023$  & $100~\rm kHz$       & ZVT-T-type   & $2$   & $4$       & $V_{\rm dc}$                & $V_{\rm dc}/2$                       & $96.60\,\%$\\ 
      \cite{ZVT_H5}       &  $2019$  & $100~\rm kHz$        & ZVT-H5      & $4$   & $2$       & $V_{\rm dc}/2$              & $V_{\rm dc}/2$                           & $97.50\,\%$ \\
     \cite{Xia_Raja}      &  $2018$  &  $400~\rm kHz$       & ZVT          & $2$   & $-$       & $V_{\rm dc}/2$             & $-$                               & $97.90\,\%$\\ 
    \cite{Amini_Farzanehfard} & $2011$ & $20~\rm kHz$       & Quasi-RDCL   & $1$    & $1$      &   $2 V_{\rm dc}$           & $2 V_{\rm dc}$                          &   $94\,\%$ \\
    \cite{ARCP}           &  $1990$  & $10–30~\rm {kHz}$   & ARCP         & $4$   & $-$       & $V_{\rm dc}/{2}$            & $-$                                  & $95.80\,\%$ \\ 
    \hline \hline
  \end{tabular*} 
  }
  \vspace{1pt}
\begin{tablenotes}[flushleft]
\scriptsize
\item[\S] $S$ — Switches,\; $D$ — Diodes.
\item[\#] Total active auxiliary component count for a single-phase DC-AC inverter operation. 
\item[\ddag] Efficiency of AARCP is shown for one power pole.
\end{tablenotes}

\vspace{2pt}

\centering 
\begin{center} \footnotesize \textsc{{\textcolor{black}{B. Supplementary comparison with representative hard-switching industrial benchmarks\textsuperscript{\S}}}} \end{center} \vspace{2pt} 
{\begin{tabular*}
{\textwidth}{@{\extracolsep{\fill}}llllll@{}} \hline \hline 
Reference & Year & \makecell{Switching \\ Frequency $(f_{sw})$ } & \makecell{DC link \\ voltage ($V_{\rm dc}$)} & \makecell{Topology} & \makecell{Full laod \\ Efficiency $(\eta)$} \\ \hline 
\cite{Infi_3L_buck} & $2025$ & $32.5~\rm kHz$ & $400~\rm V$ &3-level flying-capacitor buck at duty $= 50\%$  & $99.15\%$ \\ 
\cite{TI_ANPC} & $2022$ & $100~\rm kHz$ & $600~\rm V$ & Bidirectional, three-phase ANPC  & $97.82\%$ \\ \hline \hline
\end{tabular*} }
\begin{tablenotes}[flushleft]
\scriptsize 
\item[\S]  \textcolor{black}{Included for broader benchmarking context only; direct comparison should be interpreted with caution due to differing topology, rating, and design objectives.}
\end{tablenotes}
\end{threeparttable}
\end{table*}
\normalsize

\subsection{Performance comparison:}

Table~\ref{tab:comp}:(A) presents a broader comparison of the proposed converter with both representative auxiliary-circuit-based soft-switching topologies reported in the literature and selected hard-switching industrial reference designs. For the soft-switching category, the comparison includes the number of auxiliary active components (switches and diodes), converter switching frequency, maximum auxiliary-device voltage stress, and reported peak efficiency for DC-AC conversion. The proposed topology maintains the auxiliary-switch voltage stress at only $v_{\rm aux}$, which is only a small fraction of $ V_{\rm dc}$, typically $1/10^{\rm th}$. This feature makes the proposed approach attractive for higher-voltage applications. By contrast, the auxiliary-diode voltage stress increases with $V_{\rm dc}$ and remains the principal design trade-off. In addition, Table~\ref{tab:comp}:(B) includes two representative hard-switching industrial benchmarks to provide a broader context.

\section{Conclusion}{\label{conc}}
In this article, we propose a low-loss asymmetric auxiliary resonant commutated pole (AARCP) converter that maintains low device stress for soft-switching inverter applications. The auxiliary path conducts for only $\approx 20\,\%$ of each switching period, which limits auxiliary power consumption, and the auxiliary switch turns off with zero current switching. The approach leaves the primary control structure intact, preserves fixed frequency operation, and does not increase the voltage stress of the main switches. The auxiliary voltage is modest, which simplifies the auxiliary device selection. The benefits of the proposed method become more pronounced at higher DC-link voltages, since the auxiliary device stress is only a small fraction (typically $1/10^{\rm th}$) of $V_{\rm dc}$.
We provide detailed design procedures and an analytical breakdown of losses for every relevant component in both the main and auxiliary paths, offering clear guidance for practical sizing and optimization. 
The proposed AARCP was experimentally demonstrated on a $100~\mathrm{kHz}$, $500~\mathrm{V}$, $500~\mathrm{W}$ prototype employing high-$C_{\mathrm{oss}}$ Wolfspeed $\mathrm{C3M0016120K}$ SiC MOSFETs $(1200~\mathrm{V},~R_{\mathrm{ds,on}}=16~\mathrm{m\Omega},~C_{\mathrm{oss}}=230~\mathrm{pF})$, where ZVS of the main devices was achieved while limiting the auxiliary switch steady-state voltage stress to approximately $50~\mathrm{V}$, allowing the use of a $200~\mathrm{V}$-rated Vishay $\mathrm{SQJ20EP}$ MOSFET.

\section*{Acknowledgment}
The work presented here is supported by the U.S.
Department of Energy’s Office of Energy Efficiency and
Renewable Energy (EERE) under Solar Energy Technologies
Office (SETO) Award Number $38637$.

\balance
\bibliographystyle{IEEEtran}
\bibliography{ZVT}
\end{document}